\documentclass[11pt]{article}

\usepackage{amsmath,amssymb,amsthm}
\usepackage[authoryear,round,sort]{natbib}
\setcitestyle{aysep={},citesep={;},yysep={,}}
\usepackage{hyperref}
\usepackage{xurl} 
\usepackage{graphicx}
\usepackage{xcolor}
\usepackage[font=small,skip=4pt]{caption}
\usepackage{booktabs}
\usepackage{array}
\usepackage{tabularx}
\usepackage{placeins} 
\usepackage{authblk}
\usepackage[letterpaper,margin=1in]{geometry}

\newcommand{\figurepanel}[2]{%
  \begin{minipage}[c]{#1\textwidth}%
    \includegraphics[width=\linewidth]{#2}%
  \end{minipage}%
}
\newcommand{\Pp}{\mathbb{P}}
\newcommand{\E}{\mathbb{E}}

\newcommand{\Corr}{\mathrm{Corr}}

\theoremstyle{plain}
\newtheorem{theorem}{Theorem}
\newtheorem{corollary}{Corollary}
\theoremstyle{remark}

\title{The Calculus of Majority Correctness under Organized Influence and Peer Communication}

\author[1,3]{Dan Braha\thanks{Corresponding author. Email: \href{mailto:braha@necsi.edu}{braha@necsi.edu}}}
\author[2,3]{Marcus A. M. de Aguiar}

\affil[1]{University of Massachusetts, Dartmouth, Massachusetts, United States of America}
\affil[2]{Gleb Wataghin Institute of Physics, State University of Campinas (UNICAMP), Campinas, Brazil}
\affil[3]{New England Complex Systems Institute, Cambridge, Massachusetts, United States of America}

\date{}

\begin{document}

\newgeometry{left=0.70in,right=0.70in,top=0.60in,bottom=0.60in}
\begin{titlepage}
\thispagestyle{empty}
\maketitle

\vspace{-\baselineskip}
\noindent\begin{minipage}{\textwidth}
\centering\small
\hypersetup{hidelinks}%
\textbf{Cite as:} Braha, D., \& de Aguiar, M.\,A.\,M. (2026).
The calculus of majority correctness\\
under organized influence and peer communication. \textit{Public Choice}.\\
\url{https://doi.org/10.1007/s11127-026-01495-2}
\end{minipage}\par

\begin{abstract}

\fontsize{9.5pt}{11pt}\selectfont
\noindent We extend the Condorcet majority-correctness framework to decisions influenced by organized advocacy and peer communication, without independent private information. Our zealot--contrarian voter model allows decision makers to imitate or oppose positions promoted by peers and competing camps supporting public-interest and rent-generating alternatives. For fully mixed electorates, we derive the stationary vote-count distribution and establish that majority rule amplifies individual voters' tendency toward either alternative, despite dependence among votes. Compared with a no-peer-interaction benchmark, peer communication moves majority correctness toward one half. It reduces correctness when organized influence and voters' responses favor the public-interest alternative, but partially limits capture or backlash when they favor the rent-generating alternative, without reversing that disadvantage. With camp weights held fixed as a fully mixed electorate grows, individual and majority correctness converge to one half under every fixed departure from full conformity. Under full conformity, the stronger camp's advantage persists. Network simulations show that greater independence among votes can improve or worsen majority correctness depending on which alternative the influence process favors. The electronic supplementary material extends the analysis through five numerical studies of influence and network structure and derives complete graph limits when camp influence grows with electorate size. These findings clarify how organized influence, behavioral responses, and communication networks jointly affect collective decisions.

\end{abstract}



\end{titlepage}
\restoregeometry
\setcounter{page}{2}

\section{Introduction}
\label{intro}

The Condorcet Jury Theorem (CJT) provides an important benchmark for evaluating majority decisions. In its classical form, each voter independently selects the objectively correct alternative with a probability greater than one half. Majority rule then outperforms an individual voter, and the probability of a correct collective decision approaches one as the electorate grows \citep{condorcet1785}. For this reason, the CJT has long served as an epistemic justification for democratic decision-making: it concerns the ability of majority rule to identify an objectively correct alternative, and when voters are individually competent and their judgments are independent, aggregating their partially informative judgments can track the truth more reliably than an individual judgment \citep{listgoodin2001,estlund2008}.

The present paper extends the Condorcet majority-correctness framework to a setting in which voting is preceded by sustained attempts to influence the people who will vote. Legislators, regulators, committee members, and citizens encounter persistent messages from organized interests, parties, advocacy organizations, experts, and other political actors, while also observing and responding to one another. The resulting votes need not represent independent private information. They may instead reflect the transmission and amplification of competing sources of organized influence through a communication network. We retain the CJT's central comparison between individual and majority correctness, but replace the aggregation of independent private signals with a stochastic pre-vote influence process. The model is therefore an extension of the CJT framework for evaluating majority correctness, while remaining a model of \emph{influence aggregation} rather than a conventional model of dispersed-information aggregation.

A running example is a legislative or regulatory committee deciding whether to approve an industry-specific subsidy, protection, or regulatory exemption. Suppose that one alternative is objectively preferable according to a specified public-welfare criterion, while the other confers concentrated rents at greater diffuse social cost. An industry association, taxpayer or consumer organizations, policy experts, party leaders, and other organized actors may maintain stable positions because they have persistent material, ideological, or professional stakes in the outcome. Committee members are initially uncertain or weakly committed. During the pre-vote period, they repeatedly encounter the positions of these organized advocacy camps and of other committee members. Their final votes therefore reflect both external organized pressure and internal political communication.

The two alternatives are supported by competing organized advocacy camps. Their persistent pressure is represented in the formal model by fixed-state influence sources, conventionally called \emph{zealots} in the voter-model literature. We use \emph{zealot} only as the established technical label for a source whose state remains fixed during the modeled decision period, not as a characterization of the actor's motives or ideology. The two camps may differ in their effective influence weights. These weights need not correspond to literal headcounts: they may summarize political access, organizational resources, credibility, frequency of contact, or the persistence and intensity of advocacy. The model takes the resulting influence environment as given. It is therefore best understood as the downstream voting stage of a broader lobbying, rent-seeking, or political-agency process: organized actors have already generated an influence environment, and the model studies how that environment is transmitted through the network of decision makers before majority rule is applied.

Here, ``correct'' refers to the alternative preferred under the specified external welfare criterion. The correct alternative does not mechanically attract more organized support in the model, and free voters do not receive independent signals that identify it as correct. The model could, for example, represent a setting in which expertise, oversight, public-interest organizations, or other credible sources give the public-interest camp greater effective influence. In a capture setting, by contrast, the organized advocacy camp favoring the rent-generating alternative may be stronger. The model remains meaningful under either ordering of camp influence. When the rent-seeking camp is stronger, majority correctness helps evaluate whether the subsequent political process amplifies, attenuates, or reverses the rent-seeking camp's initial influence advantage. Thus, designating one alternative as ``correct'' and the other as ``incorrect'' provides an external welfare criterion against which the influence process is evaluated; it does not determine which camp is stronger. The two camp weights are specified separately, and either camp may have greater effective influence. Which alternative is ultimately favored also depends on how free voters respond to the positions they encounter, a separate feature introduced below.

Three components determine the influence process: the camps' influence weights, voters' tendency to imitate or oppose, and the communication network. First, the organized advocacy camps provide persistent influence and prevent the dynamics from being absorbed at consensus; the difference between their effective influence weights identifies which camp is stronger. Second, free decision makers may respond conformistically by copying an encountered position or contrarily by adopting the opposite position. If imitation dominates, greater influence by a camp tends to increase support for the alternative it advocates; if opposition dominates, greater exposure to that camp can instead reduce support for its alternative. The response rule also affects whether peer communication produces positive or negative dependence between distinct free voters. Third, the communication network determines which free voters interact with one another and therefore shapes the correlations among their final votes. Thus, the camp weights determine which camp exerts greater influence, the imitation--opposition response determines how voters react to that influence, and the network determines how peer interaction creates dependence among voters. We use the term \emph{effective directional bias} for the net tilt in post-interaction support toward the public-interest or rent-generating alternative that results jointly from the camps' relative influence and voters' tendency to imitate or oppose encountered positions. Section~\ref{voter-moments} gives its formal definition. 

In the model, free voters revise their positions through repeated social updates. At each such update, a voter samples a peer or an advocacy camp and either copies or opposes the position encountered. The baseline allows interaction between every pair of free voters; the network extensions restrict peer contacts while preserving each voter's access to both camps. We evaluate majority correctness using the stationary, or long-run, distribution of free voters' positions.

The updating rule is deliberately reduced form. It does not represent Bayesian inference, strategic bargaining, or the exchange and evaluation of reasons. Instead, it represents how political cues and peer positions can generate dependence before a vote. This mechanism is related to the voter model introduced by \citet{clifford_sudbury1973} and \citet{holley_liggett1975}, while the persistent sources correspond to zealots, stubborn agents, or inflexibles in the opinion-dynamics literature \citep{starnini2025opinion}. Their presence prevents absorbing consensus and produces a nondegenerate stationary distribution over vote counts \citep{mobilia2003,chinellato2015,xie2011}. The stationary distribution supplies the probabilities used in the paper's comparisons. Specifically, it allows us to compare the likelihood that a strict majority supports the correct (e.g., public-interest) alternative with the corresponding likelihood for an individual post-interaction voter and with the majority probability in a no-peer-interaction counterfactual in which voters remain exposed to the same organized advocacy camps but do not influence one another.

We establish four main results. First, we obtain a finite-electorate Condorcet-type result. Whenever a post-interaction free voter is more likely than not to support the correct alternative, a strict majority is even more likely to support it. Thus, despite the dependence among votes generated by the influence process, majority rule improves on an individual post-interaction voter when that voter is more likely than not to be correct. The symmetric result also holds when the individual voter is more likely to support the incorrect alternative: majority rule then makes a correct outcome still less likely. Majority rule therefore amplifies the post-interaction voting tendency indicated by the effective directional bias; it does not determine whether that tendency is aligned with public welfare.

Second, we characterize the effect of horizontal political communication. We compare peer interaction with a benchmark in which voters respond to the same advocacy camps but do not influence one another. On a complete graph, peer interaction moves majority correctness toward one half. It therefore lowers majority correctness when camp influence and voters' responses jointly favor the public-interest alternative, and raises it when they jointly favor the rent-generating alternative. In the latter case, majority correctness nevertheless remains below one half. For example, peer interaction partly offsets a stronger rent-seeking camp's advantage when voters are more likely to imitate than oppose. It also limits the backlash against a stronger public-interest camp when voters are more likely to oppose than imitate.

Third, we characterize large-electorate behavior on complete graphs when both advocacy-camp influence weights remain fixed as the number of free voters grows. Holding these weights fixed lets us study the effect of a larger electorate without simultaneously increasing organized influence. As the electorate grows, each voter has more peers available for interaction and becomes less likely to encounter an advocacy camp. With any fixed departure from full conformity, both individual and majority correctness then approach one half. Under full conformity, the stronger camp's advantage persists, and majority rule amplifies the individual voting tendency, whether it favors the public-interest or rent-generating alternative. We also examine whether these conclusions persist when organized influence grows along with the electorate. As the number of decision makers increases, competing camps may expand lobbying efforts and political contacts to prevent their influence from being diluted; higher camp weights represent the resulting increase in effective reach. The electronic supplementary material (ESM) studies this extension numerically in Section~F and analytically in Section~G. For example, on complete graphs, when both camp weights grow proportionally to electorate size with unequal coefficients, the majority selects the stronger camp's alternative with probability tending to one, even when contrarian responses remain possible, provided voters are more likely to imitate than oppose.

Fourth, the network simulations show how network structure affects vote dependence and majority correctness. Within the network families and parameter settings examined, different network structures transmit the same repeated exposure to competing organized advocacy camps in different ways. Scale-free networks dominated by hubs generally generate stronger positive vote correlations, whereas ring and small-world networks with low rewiring preserve weaker dependence. The associated majority correctness ranking is direction dependent: when the effective directional bias favors the correct alternative, stronger dependence is associated with lower majority correctness; when it favors the incorrect alternative, the ranking can reverse. Thus, the simulations suggest that network dependence affects how strongly
that bias is translated into the collective outcome: weaker dependence allows majority correctness to move farther from one half in the direction of that bias, whereas stronger dependence keeps majority correctness closer to one half. ESM Sections~B and~C examine the scope of these conclusions by providing broad numerical robustness analyses across parameter ranges, influence strengths and imbalances, and sparse network structures.

These findings can be interpreted in public choice terms. The pre-vote influence process can favor either the public-interest or the rent-generating alternative, depending on the relative influence of the two camps and on whether voters tend to imitate or oppose the positions they encounter. Majority rule then amplifies the post-interaction vote tendency; it does not by itself distinguish socially beneficial influence from capture. Peer communication changes both the probability that individual voters support each alternative and the dependence between their final votes, even though every free voter remains directly exposed to both organized advocacy camps. Network structure matters because it determines which free voters influence one another and how strongly their final votes are correlated. Highly centralized networks can create stronger common movement, whereas more local networks may preserve greater independent variation across voters. The paper therefore asks how organized influence, voters' responses to that influence, and institutional communication structure jointly determine whether collective political choice supports the externally defined public-interest alternative.

\section{Related Literature}
\label{literat}

The analysis draws on four literatures. Public choice models of regulation, rent-seeking, lobbying, and political agency motivate the competing sources of organized influence. The literature on the CJT and correlated voting provides the majority correctness benchmark. Research on social learning and political communication explains why interaction before voting can create dependence among voters. Finally, research on voter models with zealots and contrarian responses supplies the reduced form dynamics studied here.

A long public choice tradition studies how organized groups convert concentrated stakes into political influence \citep{buchanan_tullock1962}. Regulation may be supplied in response to demands from organized economic interests, and competition among pressure groups can determine the distribution of political benefits and costs \citep{stigler1971regulation,becker1983pressure}. Formal lobbying models further analyze how contributions, information, and access affect policy choices made by political agents \citep{grossman_helpman1994,potters_vanwinden1992,austensmith1993}. Related work on committee capture emphasizes that institutions are embedded in environments containing voters, agencies, and interest groups, so the positions of political decision makers can be endogenous to persistent external pressure \citep{bendor_moe1986}. Research on political networks likewise shows that information and influence often travel through brokers and repeated relationships rather than through isolated bilateral contacts \citep{carpenter_esterling_lazer2004}.

Our model does not endogenize lobbying expenditures, group formation, or the allocation of access. Instead, it takes the realized strength of competing advocacy camps as an input to a subsequent influence process over a network of interacting decision makers. Its contribution to this literature is therefore to characterize a transmission mechanism between organized pressure and collective choice. It asks how peer communication among political agents transforms a given difference in effective influence between the competing advocacy camps, how that communication creates correlation among the political agents' final votes, and how the structure of the communication network affects the probability that majority rule selects the public-interest alternative. In this sense, the camps' influence weights are reduced form measures of effective political pressure: they summarize the political reach and strength of each camp rather than literally counting individuals who never change their opinions.

Condorcet's jury theorem (CJT), first articulated in 1785, remains a foundational result in social choice theory \citep{black1958,kazmann1973,grofman1975,mccannon2015}. More broadly, it has long served as a central formal expression of the ``wisdom of crowds,'' influencing work in fields ranging from philosophy and political science to law, economics, and finance \citep{mccannon2015}. Its appeal lies in the idea that, under suitable conditions, collective decisions can outperform individual judgments and become more reliable in larger groups \citep{mccannon2015}.

In its classical form, the CJT rests on several strong assumptions: homogeneous voter competence with $p>0.5$, meaning that every voter is equally more likely than not to choose the correct alternative; statistical independence, so that voting errors are uncorrelated; and simple majority rule applied to these independent judgments, with no pre-vote communication that could induce dependence \citep{kazmann1973,grofman1975,mccannon2015}. Under these conditions, the probability that the majority is correct exceeds that of any individual voter, the nonasymptotic part of the theorem, and rises with group size, converging to $1$ as the number of voters tends to infinity, the asymptotic part. Real electorates, however, rarely satisfy all of these assumptions simultaneously. A large literature has therefore examined how heterogeneity in competence and dependence among votes affect this conclusion, identifying settings in which collective accuracy remains high as well as settings in which it can fail.
 
One major line of research relaxes the assumption of homogeneous competence. Condorcet's original theorem assumes identical voters, but real electorates differ in ability. Early extensions showed that its asymptotic conclusion can remain valid under heterogeneous success probabilities, provided voters are, on average, better than random. More precisely, under independence and mild regularity conditions, majority accuracy still converges to $1$ as group size grows whenever mean competence exceeds $0.5$ \citep{boland1989,owen1989,berend1998}. Finite electorate results are more delicate. If additional voters are substantially less competent, the dilution of average ability can outweigh the benefit of larger numbers, causing majority accuracy to decline initially as the group expands \citep{karotkin2003}. This raises the possibility of an ``optimal'' committee size in some settings, beyond which adding voters reduces performance \citep{karotkin2003}. Nevertheless, majority voting often remains robust: under many competence profiles, the majority's accuracy exceeds the average voter's accuracy and can sometimes even exceed that of the most competent individual in the group \citep{grofman1983thirteen,berend1998,boland1989,benyashar2000nonasymptotic}.

Perhaps the most difficult CJT assumption to relax, and arguably the most consequential in real-world settings, is the independence of voters' information and votes. Once voters' information or choices are correlated, the familiar CJT probability calculations no longer apply in the same way, and the epistemic gains from large electorates can be substantially weakened \citep{nitzan1982optimal,boland1989modelling,ladha1992condorcet,berg1993condorcet,ladha1993condorcet,kaniovski2010aggregation,pivato2017epistemic}. Dependence can arise through shared information sources, common cues, mutual influence, or the contagion of opinions generated by deliberation. One simple and important mechanism is common influence, such as an opinion leader or an external source like advertising or a promotional campaign: many voters respond to the same message, so their decisions move together rather than reflecting independent information. \citet{boland1989modelling} formalize this idea and show that even a single highly influential source can impose an upper bound on group accuracy, no matter how large the electorate becomes. In the limiting case, if many voters simply follow the same source, the collective decision effectively reproduces that source, and enlarging the electorate contributes little additional information. Along similar lines, \citet{dietrich2004model} and \citet{dietrich2013epistemic,dietrich2013independent} show that when voters rely on only a small number of imperfect shared information sources, the asymptotic CJT can fail: enlarging the electorate does not make the collective decision more reliable than those underlying sources. 

More generally, as positive dependence strengthens, the informational advantage of majority rule diminishes. Negative dependence, by contrast, can improve aggregation because voters are more likely to make different mistakes, allowing one voter's error to be offset by another's correct choice. \citet{ladha1992condorcet} makes this point precise in an extension of the CJT with correlated votes, deriving conditions, in terms of average competence and overall dependence, under which majority rule still outperforms the average voter, and showing how negative dependence across groups can increase majority accuracy even when some voters are poorly informed. A related conclusion appears in \citet{berg1993condorcet}, where dependence is modeled using a P\'olya--Eggenberger framework. In that setting, strong positive correlation can prevent majority accuracy from approaching certainty as the electorate grows, whereas weaker or negative dependence can improve the probability of a correct majority. In a complementary approach, \citet{ladha1993condorcet} models dependence through a shared latent informational component. Assuming exchangeable, symmetrically dependent votes, and applying de Finetti's theorem, he represents votes as conditionally i.i.d.\ Bernoulli variables given a random common parameter, which can be interpreted as a shared information source or as a common component in the way evidence is processed. Within this framework, he shows that majority rule can still outperform an individual voter under broad conditions, although the advantage declines as correlation increases. \citet{berend2007monotonicity} provide general conditions under which the nonasymptotic CJT guarantee holds for committees of correlated voters, and \citet{peleg2012extending} extend this line of work by deriving broad necessary and sufficient conditions under which correlated electorates satisfy the CJT. 

Later work shows that the effect of correlation cannot be summarized by a single number without additional structural assumptions. \citet{kaniovski2010aggregation} emphasizes an ``aggregation'' problem: specifying individual competence and pairwise correlation does not uniquely determine the joint distribution of votes, and different dependence structures consistent with the same pairwise correlations can produce very different majority accuracies. He derives two contrasting jury theorem results for homogeneous electorates based on different resolutions of this aggregation problem, and develops a bounds approach that computes the best- and worst-case majority accuracy compatible with a given competence and dependence specification. Complementing this, \citet{pivato2017epistemic} develops a general large population theory of epistemic democracy with correlated voters, showing that truth-tracking can still emerge under correlation when the average covariance between voters becomes small as the population grows. He further shows that this condition is compatible with dependence generated by social networks, for example through mainly local correlations, and with DeGroot-type deliberation when influence is sufficiently diffuse. Overall, these results clarify both why dependence can undermine CJT-style guarantees and when, despite correlation, large electorates can remain reliably accurate. 

Another crucial CJT assumption is that voters form judgments in isolation, without strategic behavior or pre-vote communication. In practice, however, voters observe others' choices, exchange opinions, and sometimes share, withhold, or strategically disclose evidence. These interactions also induce dependence, but through mechanisms that differ from those discussed above. We distinguish four strands of this literature: sequential observational learning (cascades), repeated exchange on networks (na\"ive and Bayesian learning), evidence-based deliberation and disclosure protocols, and reduced-form local-update opinion dynamics (majority dynamics and voter-type rules). The fourth strand is closest to our model. The four strands differ in what is communicated---actions, stated beliefs, or underlying evidence---and in how that information is processed, whether through Bayesian or strategic inference or through reduced-form heuristic updating.

\noindent\textbf{(i)} \emph{Sequential observational learning} models pre-vote communication through the observation of others' actions. A central example is herding through informational cascades. In sequential settings, early actions can shape later choices, and \citet{bikhchandani1992theory} show that once an initial sequence of decisions points in one direction, later voters may rationally disregard their own signals and follow the apparent consensus, potentially locking the group into an incorrect outcome; see also \citep{banerjee1992simple}. This highlights an important limitation of the CJT intuition: large electorates need not aggregate information well when individuals learn from others' actions, because observed choices generate dependence even in the absence of deception or a single common source. Subsequent theoretical, experimental, and empirical work documents cascade and herding dynamics in settings ranging from laboratory markets and financial trading to elections and polling environments \citep{bikhchandani2024information,shachat2022informational,granzier2023coordination,harmon2015anticipating,braha_deaguiar2017}. 

\noindent\textbf{(ii)} \emph{Repeated belief exchange on networks} treats deliberation as iterative opinion exchange over a social graph under either non-Bayesian (na\"ive) or Bayesian learning. Two broad frameworks have been studied. In the non-Bayesian, or na\"ive, approach, often represented by the DeGroot averaging process \citep{degroot1974}, individuals repeatedly take weighted averages of their neighbors' opinions or beliefs and may converge to a consensus. 
A central question is whether that consensus tracks the true state. \citet{golub2010naive} show that if long-run influence is sufficiently diffuse, so that no individual or small group remains disproportionately influential, then as society grows, the consensus is correct with high probability. In fully Bayesian models of network learning, agents update posteriors based on neighbors' reports; \citet{acemoglu2011bayesian} show that even under Bayesian rationality some observation structures lead to learning failures, whereas others support asymptotic learning. These results show that communication can spread useful information but can also create dependence that weakens information aggregation.

The large-society results in our model are related to \citet{golub2010naive}, but the underlying dynamics and aggregation problems are different. Golub and Jackson begin with independent noisy private signals and use DeGroot updating, which, conditional on the initial beliefs and network, evolves deterministically through repeated weighted averaging. In the standard strongly connected case, beliefs converge to a consensus, and their asymptotic question is whether that consensus converges to the truth; wisdom obtains when no individual retains nonvanishing long-run influence. Our free voters, by contrast, begin without independent informative signals, and the pre-vote influence process remains stochastic as voters repeatedly respond to organized advocacy camps and to one another. In the main analysis below, the camps' effective influence weights are held fixed as the electorate grows. With any persistent possibility of contrarian response, both individual and majority correctness then converge to one half, whereas under full conformity the majority retains a nontrivial camp-dependent limit. ESM Section~G relaxes the fixed-weight assumption and yields several additional large-electorate limits. Depending on how the camps' influence advantage grows relative to the electorate and to vote fluctuations, majority correctness can converge to one half, to a nontrivial probability between one half and one, or to one when the public-interest alternative is favored, with symmetric outcomes below one half when the rent-generating alternative is favored. Thus, Golub and Jackson ask when a network successfully aggregates dispersed private information into an accurate limiting belief, whereas our asymptotic analysis asks how persistent organized influence and stochastic peer interaction determine the probability of a correct majority as the electorate grows.

\noindent\textbf{(iii)} \emph{Evidence-based deliberation and disclosure} focuses on the exchange of reasons or private evidence, and is commonly organized into normative-democratic, social-choice-theoretic, and game-theoretic perspectives. A distinct literature asks when \emph{deliberation itself} is epistemically beneficial, emphasizing the exchange of evidence rather than merely the exchange of opinions. 
One strand, rooted in normative democratic theory, argues that inclusive discussion can improve truth-tracking by pooling dispersed information and enabling mutual criticism, while also stressing that these epistemic gains depend on institutional and informational conditions \citep{estlund2018epistemic}. A second strand, in social choice theory, develops formal ``wisdom of deliberating crowds'' results. For example, \citet{dietrichspiekermann2025} propose a probabilistic model of evidence-based opinion formation and derive deliberation-specific jury theorem results, clarifying mechanisms through which deliberation can improve truth-tracking while also identifying regimes in which it can reduce majority competence, especially through overcounting widely shared evidence. A third strand, in game theory, models deliberation as strategic or semi-strategic communication and disclosure. In particular, \citet{dingpivato2021} study round-by-round disclosure of private evidence by Bayesian agents who attempt to persuade others toward their current beliefs, and show that full information pooling arises only under specific structural conditions, including the presence of ``neutral'' agents and features of the decision environment. Relative to these evidence-centered models, our model deliberately abstracts from reason-giving and evidence transmission to isolate the role of social influence. 

\noindent\textbf{(iv)} \emph{Reduced-form local-update opinion dynamics} replace explicit belief or evidence exchange with simple neighbor-based rules, such as majority dynamics. In \emph{majority dynamics}, individuals repeatedly update by adopting the local majority among their neighbors before a final population-wide vote. \citet{mossel2014majority} study this process as a networked analogue of Condorcet-type aggregation: agents begin with i.i.d.\ private opinions that are slightly biased toward the correct alternative, interaction then induces correlation, and the question is whether the final vote selects the correct outcome with probability tending to one as the population grows. They show that the answer depends sharply on network structure. On sufficiently symmetric graphs, efficient aggregation persists. However, they also construct graph families for which interaction blocks aggregation, so that the probability of an incorrect outcome remains bounded away from zero. For expander graphs, they further show that if the initial bias is sufficiently strong relative to the degree and expansion properties of the graph, repeated majority updates can amplify that advantage and lead to eventual unanimity on the correct alternative. More broadly, these models suggest that collective accuracy depends not only on how votes are counted, but also on who influences whom before the vote.

Our model differs from majority dynamics in two important respects: a free voter may imitate or oppose the position encountered from either another free voter or a committed influence source, and the model includes persistent committed sources whose states do not change. The opinion dynamics literature distinguishes several meanings of zealotry \citep{starnini2025opinion}. Early formulations allowed a biased or ``flexible'' zealot to return spontaneously to a preferred state, whereas the now standard inflexible zealot never changes state \citep{mobilia2003,mobilia2007zealotry,chinellato2015}. Related models use the terms stubborn agents or inflexibles, especially in economic network models and majority rule settings. Zealotry may involve only one side, with all committed actors supporting one state, or be mixed, with competing sets of inflexible zealots supporting opposing states.

In conventional voter models with two states, inflexible zealots eliminate absorbing consensus and sustain a nondegenerate stationary distribution \citep{mobilia2003,mobilia2007zealotry,braha_deaguiar2017,chinellato2015}. Work on mixed zealotry derives stationary vote count laws for fully mixed populations and studies how zealot number, imbalance, and network structure affect concentration and transitions between stationary regimes \citep{mobilia2007zealotry,chinellato2015}. Extensions consider nonlinear and noisy updating, partial or targeted exposure to zealots, external influence that varies over time, and the placement or control of committed nodes on networks \citep{starnini2025opinion}. This literature primarily studies consensus, coexistence, fragmentation, stationary vote shares, and control.

Contrarian behavior also has several nonequivalent meanings in opinion dynamics models. Under an \emph{annealed} rule, contrarian behavior is a probabilistic response available to any updating agent from one update to the next; under a \emph{quenched} rule, contrarianism is a fixed characteristic assigned to a designated subset of agents. Contrarians may oppose a local majority, oppose conformists, oppose other contrarians, or oppose every encountered opinion source \citep{galam2004contrarian,masuda2013contrarian,starnini2025opinion}. Other variants allow ``reasonable contrarians'' to oppose ordinary majorities but conform when support becomes overwhelming, generating oscillatory or more complex collective behavior \citep{bagnoli2015reasonable}. Noisy voter models with contrarians provide another route to persistent disagreement and altered stationary distributions \citep{khalil2019contrarians}. These differences are important because results obtained under one contrarian rule do not automatically transfer to another.

The model introduced here combines mixed inflexible zealotry with an annealed imitation--opposition response in a specific way that, to our knowledge, has not previously been introduced in the voter model literature. At each social update, a free voter may imitate or oppose the position encountered from either another free voter or a committed influence source, while the two competing committed camps remain fixed in state. For fully mixed populations, we derive the exact finite population stationary law for this new binary process. We then use that law to analyze majority correctness by comparing a majority with a voter after interaction, peer interaction with the no-peer-interaction benchmark under the same committed influence, and finite versus large electorates. We also analyze how the new process behaves on sparse and structured communication networks, including how network structure changes vote dependence and majority correctness. Accordingly, we introduce a new zealot--contrarian voter model, derive its exact solution on fully mixed populations, analyze it on sparse and structured networks, and apply it to majority voting---a question distinct from the consensus, coexistence, and phase behavior more commonly studied in this literature.

The model does not claim that socially connected crowds discover truth from dispersed evidence. It is an analysis of how an externally evaluated policy advantage or disadvantage is transmitted through a political influence process operating on a communication network. Majority correctness depends on which camp is more influential, how decision makers react to influence, and whether the communication network preserves independent variation across voters or instead produces more synchronized and correlated voting. This framing connects the mathematical results directly to organized interests, agency loss, and institutional mediation.

\section{Contributions and Roadmap}
\label{Roadmap}

The paper is organized around four questions. First, what vote distribution emerges in the long run when competing organized advocacy camps act through a population whose members may imitate or oppose the political positions they encounter? Second, when does majority rule improve on a randomly selected decision maker after that influence process has occurred? Third, what is the effect of adding peer communication while keeping the external organized influence environment fixed? Fourth, what happens to individual and majority correctness as the decision-making body grows?

The first contribution, developed in Theorem~\ref{thm:stationary-binary-contrarian} and Corollary~\ref{cor:moments-corr}, establishes the analytical basis for the majority correctness results that follow. For a fully mixed population, we derive the stationary vote count distribution and the associated marginal correctness probability and pairwise vote correlations among free voters, which quantify how strongly their votes become correlated through interaction. We then show that, under the stated mean-field approximation, an Erd\H{o}s--R\'enyi network is described by the same fully mixed formulas after rescaling the organized influence weights. These results distinguish the roles of the three model ingredients: the organized advocacy camps determine the underlying camp imbalance; the imitation--opposition response determines whether that imbalance is transmitted or reversed, thereby generating the effective directional bias; and the peer-interaction network determines how influence is transmitted among free voters and how strongly their final votes are correlated.

The second contribution, Theorem~\ref{thm:majority-complete-finite}, establishes a finite electorate comparison between strict majority correctness and the correctness of a free voter after interaction. When such a voter is more likely than not to support the objectively correct alternative, a strict majority is more likely to be correct than that voter. This extends the finite electorate comparison at the heart of the CJT to a vote distribution in which dependence among free voters is generated endogenously. Its interpretation is nevertheless narrower than the classical CJT: majority
rule amplifies the post-interaction voting tendency in the direction indicated by the effective directional bias; it does not aggregate independent private evidence.

The third contribution, Theorem~\ref{thm:majority-no-peer-interaction}, concerns the effect of horizontal peer communication. We compare the interacting electorate with a no-peer-interaction benchmark in which free voters remain exposed to the same organized advocacy camps but do not influence one another. The theorem shows that peer interaction pushes the majority outcome toward a more even contest between the two alternatives. If the combined camp imbalance and imitation--opposition response favor the correct alternative, peer interaction lowers majority correctness. When these forces favor the incorrect alternative, peer interaction instead raises majority correctness relative to the no-peer-interaction benchmark. This partially mitigates the adverse tendency but does not overturn it, because a correct majority remains less likely than not. The comparison therefore isolates horizontal communication from external advocacy without treating communication as intrinsically beneficial or harmful. Its public choice implication depends jointly on which camp has greater organized influence and on whether political agents tend to transmit or oppose the positions they encounter.

The fourth contribution, Theorems~\ref{thm:majority-large-n-r1} and~\ref{thm:majority-large-n-mixed}, concerns large electorate asymptotics. When the effective influence weights of the organized advocacy camps remain fixed as the electorate grows, every persistent departure from full conformity leads to the same limiting outcome: both individual and majority correctness approach one half. Under full conformity, by contrast, Theorem~\ref{thm:majority-large-n-r1} gives a sharply different result: the limiting majority probability remains on the side favored by the more influential camp, exceeding one half when the public-interest camp is stronger and falling below one half when the rent-seeking camp is stronger. Together, the two theorems identify full conformity as the unique asymptotic tipping point under fixed organized influence, separating the random choice limit under every persistent departure from full conformity from the nontrivial limiting majority probability determined by the camp weights under full conformity. ESM Section~G relaxes the fixed effective influence weights assumption and derives large electorate results, within the conformity-dominant and full-conformity regimes, when both organized camp weights grow with electorate size.

For the network families examined, the simulations indicate that the analytical results for the complete graph remain informative beyond the fully mixed setting. They also suggest how network structure affects majority correctness through the effective independence of voters' final choices. Within the network families and parameter values examined, hub-dominated structures generally generate stronger positive vote correlations and less independent variation, whereas more local structures preserve greater effective independence. In the main simulations, where the effective directional bias favors the correct alternative, greater effective independence is associated with higher majority correctness. ESM Section~C shows that when the effective directional bias instead favors the incorrect alternative, this ordering can reverse. Across these comparisons, weaker dependence allows majority correctness to move farther from one half in the direction of the effective directional bias, whereas stronger dependence keeps
majority correctness closer to one half.

The ESM contains all proofs of the main results in
Section~A and extends the analysis numerically and analytically. ESM Sections~B and~C provide broader numerical evidence for the qualitative finite-electorate comparison patterns in Theorems~\ref{thm:majority-complete-finite} and
\ref{thm:majority-no-peer-interaction} across the parameter ranges and sparse network families examined. ESM Sections~D--F examine the scope of Theorems~\ref{thm:majority-large-n-r1} and~\ref{thm:majority-large-n-mixed} when some of their assumptions are relaxed. ESM Section~D considers increasing electorate sizes on sparse networks, ESM Section~E considers fixed and growing neighborhoods on ring and random regular networks, and ESM Section~F considers organized influence that grows with electorate size.

The remainder of the paper is organized as follows. Section~\ref{voter} develops the zealot--contrarian model and establishes its stationary vote count distribution, together with the associated individual correctness probability and pairwise vote correlations among free voters. Section~\ref{majority} presents two finite-electorate Condorcet type results for strict majority correctness, together with the large electorate asymptotic analysis. Section~\ref{simulations} reports the network simulations. Section~\ref{discussion} draws the political economy implications directly from the model in terms of organized influence, political agency, capture, and institutional communication structure.

\section{The zealot--contrarian voter model on fully mixed populations}
\label{voter}

This section develops the downstream influence transmission model used throughout the paper. The organized political environment is summarized by competing committed influence sources, while the free voters communicate within an institutional or social network before taking a majority vote. The mathematical goal is to obtain the stationary probability distribution of the vote count generated by this process. That distribution is not itself the substantive endpoint; it supplies the probabilities needed to evaluate majority correctness and how horizontal peer communication affects the ability of political decision makers to act in the public interest.

\subsection{Model setup and stationary distribution}
\label{voter-two}

Consider a population of $n+\alpha_1+\alpha_2$ individuals choosing between two alternatives, labeled $1$ and $2$, in a collective decision. Alternative~$1$ is evaluated as objectively correct according to an external factual or public welfare criterion. In the running example, the free voters may be members of a legislative or regulatory committee, while the two organized advocacy camps represent actors supporting the public-interest alternative (alternative~$1$, which is objectively correct in this example) and the rent-generating alternative (alternative~$2$), respectively. Only $n$ individuals are \emph{free voters}; the remaining $\alpha_1$ and $\alpha_2$ represent \emph{committed influence sources}---conventionally called \emph{zealots} in the voter model literature \citep{chinellato2015}---supporting alternatives $1$ and $2$, respectively. In the formal analysis, we use \emph{zealot} for these sources with fixed states and \emph{organized advocacy camp} for their substantive political interpretation. Zealots never change their states during the modeled decision period, whereas free voters update their \emph{vote intentions} through social interaction; for brevity we refer to a free voter's current intention as its \emph{vote}. In network language, free voters are \emph{free nodes} and zealots are \emph{frozen nodes} \citep{chinellato2015}. Although $\alpha_1$ and $\alpha_2$ are introduced as counts, all results below extend to arbitrary real $\alpha_1,\alpha_2>0$. In that case they are naturally interpreted as the camps' effective influence weights, summarizing such features as access, organizational capacity, credibility, or message intensity, rather than as literal numbers of committed individuals. Each node has a \emph{state} (vote) in $\{1,2\}$.

Because the population is fully mixed (complete interaction graph), the system state at time $t$ is completely determined by
the number of free voters supporting alternative~$1$. Let $X_t\in\{0,1,\dots,n\}$ denote this number. Thus $X_t=k$ means that
$k$ free voters currently support alternative~$1$ and $n-k$ support alternative~$2$.

We use the following update rule.
At each time step, a free node is selected uniformly at random. With probability $\ell\in[0,1)$ (\emph{retention/inertia}) it keeps its current vote. With probability $1-\ell$ (\emph{social update}) it draws an \emph{influence source} as follows: each of the other $n-1$ free voters is selected with weight $1$, and two exogenous sources favoring alternatives $1$ and $2$ are selected with weights $\alpha_1$ and $\alpha_2$, respectively. When $\alpha_1,\alpha_2$ are integers, this is equivalent to sampling uniformly from the remaining $n-1+\alpha_1+\alpha_2$ individuals (free or frozen) in an augmented population that contains $\alpha_1$ and $\alpha_2$ frozen nodes. For non-integer $\alpha_i$, it is simply a weighted-sampling representation of external influence. If the sampled source supports alternative $s\in\{1,2\}$, then the updating voter's new vote is
\begin{equation*}
\text{new vote}=\begin{cases}
\text{copies vote $s$}, & \shortstack[l]{\text{w.p. } $r$\\\text{(conformist imitation)}},\\[0.25em]
\text{switches to vote $3-s$}, & \shortstack[l]{\text{w.p. } $1-r$\\\text{(contrarian response)}}.
\end{cases}
\end{equation*}
The parameter $r\in[0,1]$ tunes the society from fully contrarian ($r=0$) to purely imitative ($r=1$), with $r=\tfrac12$
corresponding to an unbiased ``coin-flip'' response to sampled votes.

The three components of the mechanism can now be read separately. The weights $\alpha_1$ and $\alpha_2$ determine the persistent external pull supplied by the two organized advocacy camps. The same imitation probability $r$ applies to encounters with peers and with either advocacy camp; the tendency to imitate or oppose therefore does not depend on the type of influence source. The interaction graph determines which free voters are connected and can communicate with one another, and hence which peer votes can be repeatedly encountered during the updating process. By structuring these channels of peer interaction, the interaction graph also shapes how the external pull supplied by the advocacy camps is relayed through the body of decision makers. Retention changes the speed of updating but, as shown below, not the stationary distribution.

Since only one free voter is updated at each step, if $X_t=k$ then $X_{t+1}\in\{k-1,k,k+1\}$. Writing
$D:=n-1+\alpha_1+\alpha_2$, the one-step transition probabilities are
\begin{align}
P_{k,k+1}
&=(1-\ell)\,\frac{n-k}{n}\cdot
\frac{r(k+\alpha_1)+(1-r)(n-k-1+\alpha_2)}{D}, \label{eq:P_up_contrarian}\\
P_{k,k-1}
&=(1-\ell)\,\frac{k}{n}\cdot
\frac{r(n-k+\alpha_2)+(1-r)(k-1+\alpha_1)}{D}, \label{eq:P_down_contrarian}
\end{align}
and $P_{k,k}=1-P_{k,k+1}-P_{k,k-1}$ (with the natural boundary conventions). For example, \eqref{eq:P_up_contrarian}
is the probability that the updated voter is currently in state~$2$, $(n-k)/n$, times the probability of a social update,
$(1-\ell)$, times the probability that the update results in adopting state~$1$: either by imitating a sampled $1$-node
(with probability $r(k+\alpha_1)/D$) or by responding contrarily to a sampled $2$-node (with probability $(1-r)(n-k-1+\alpha_2)/D$).

For $\alpha_1,\alpha_2>0$ and $\ell<1$, we have $P_{k,k+1}>0$ for $k<n$ and $P_{k,k-1}>0$ for $k>0$, so the chain has no absorbing states.
Since $P_{k,k}>0$ for all $k=0,1,\dots,n$, the chain is aperiodic. Moreover, every state communicates with every other through $\pm1$ moves
(irreducibility), and therefore the chain admits a unique stationary distribution.

We next state the stationary distribution for the binary zealot--contrarian voter model on fully mixed populations.

\begin{theorem}
\label{thm:stationary-binary-contrarian}
Let $n\in\mathbb{N}$, $\alpha_1,\alpha_2>0$, $\ell\in[0,1)$, and $r\in[0,1]$. Under the above dynamics,
$\{X_t\}$ is an irreducible and aperiodic birth--death chain on $\{0,1,\dots,n\}$ with a unique stationary distribution
$\pi(k)=\mathbb{P}(X=k)$, independent of $\ell$.

\smallskip
\noindent\emph{(i) The unbiased case $r=\tfrac12$.}
In stationarity,
\[
X\sim \mathrm{Binomial}\!\left(n,\tfrac12\right),
\qquad
\pi(k)=2^{-n}\binom{n}{k},\qquad k=0,1,\dots,n.
\]

\smallskip
\noindent\emph{(ii) The biased case $r\neq\tfrac12$.}
Let $a:=2r-1$ and define
\begin{equation}
\label{eq:def-theta-beta_maintext}
\theta:=\frac{r\alpha_1+(1-r)(n-1+\alpha_2)}{a},
\qquad
\beta:=\frac{(1-r)\alpha_1+r(n-1+\alpha_2)}{a}-n+1.
\end{equation}
Then the unique stationary distribution is
\begin{equation}
\label{eq:pi-binary-contrarian}
\pi(k)=\binom{n}{k}\,\frac{(\theta)_k\,(\beta)_{n-k}}{(\theta+\beta)_n},
\qquad k=0,1,\dots,n,
\end{equation}
where $(x)_m:=x(x+1)\cdots(x+m-1)$ is the Pochhammer (rising) factorial, with $(x)_0:=1$. Equivalently, using $(x)_m=m!\binom{x+m-1}{m}$,
\[
\pi(k)=
\frac{\displaystyle \binom{\theta+k-1}{k}\,\binom{\beta+n-k-1}{n-k}}
{\displaystyle \binom{\theta+\beta+n-1}{n}},
\qquad k=0,1,\dots,n,
\]
with generalized binomial coefficients extended to real parameters via the gamma function.

In particular, when $r>\tfrac12$ (conformist dominant), the parameters $\theta$ and $\beta$ are strictly positive and \eqref{eq:pi-binary-contrarian} is a genuine Beta--Binomial distribution. When $r<\tfrac12$ (contrarian dominant), both $\theta$ and $\beta$ are strictly negative. In this case, the same closed form remains a valid stationary count distribution, but it is not a genuine Beta--Binomial distribution. For $r=\tfrac12$, the stationary distribution is $\mathrm{Binomial}(n,\tfrac12)$ as in part~(i).
\end{theorem}

The proof of Theorem~\ref{thm:stationary-binary-contrarian} is provided in ESM Section~A.1.

The stationary distribution in Equation~\eqref{eq:pi-binary-contrarian} maps a fixed organized influence environment into the long run distribution of free votes. In the conformity-dominant regime $r>\tfrac12$, the parameters $\theta$ and $\beta$ of the stationary distribution are strictly positive. In this case, Equation~\eqref{eq:pi-binary-contrarian} is a genuine Beta--Binomial distribution. Equivalently, the stationary distribution has the usual Beta--Binomial mixture representation: first draw $\Theta\sim\mathrm{Beta}(\theta,\beta)$ and then, conditional on the realized value of $\Theta$, draw $X$ from a $\mathrm{Binomial}(n,\Theta)$ distribution. At $r=1$, the model reduces to the conventional zealot voter model, for which $\theta=\alpha_1$, $\beta=\alpha_2$, and the stationary vote count is Beta--Binomial \citep{chinellato2015}. In contrast, when $r<\tfrac12$, both $\theta$ and $\beta$ are strictly negative. The stationary distribution is then not a genuine Beta--Binomial distribution: Equation~\eqref{eq:pi-binary-contrarian} remains a valid stationary count distribution through its Pochhammer representation, but it cannot have the Beta--Binomial mixture representation described above. At $r=\tfrac12$, the stationary distribution is instead the independent $\mathrm{Binomial}(n,\tfrac12)$ distribution. As shown in Section~\ref{voter-moments}, for $n\ge2$ Equation~\eqref{eq:pi-binary-contrarian} generates positive pairwise vote correlations among free voters when $r>\tfrac12$, independence when $r=\tfrac12$, and negative pairwise vote correlations when $r<\tfrac12$. The same section shows that the stationary distribution determines the marginal correctness probability that a free voter supports alternative~1, which may be below, equal to, or above one half. Relative to the conventional copy-only zealot voter model, allowing both imitation and opposition therefore produces a richer family of stationary distributions. This added behavioral flexibility is particularly useful for the public choice interpretation because an encountered vote may be transmitted to a political decision maker or may instead trigger adoption of the opposite vote, rather than always being mechanically copied. Section~\ref{voter-moments} below establishes exact expressions for both the marginal correctness probability and the pairwise vote correlation, both of which will be central to the majority correctness analysis and to comparisons of strict majority correctness across sparse interaction networks.


\subsection{Marginal correctness probability and pairwise correlation}
\label{voter-moments}

For the subsequent majority correctness analysis, the stationary distribution in Equation~\eqref{eq:pi-binary-contrarian} supplies two distinct quantities: the marginal correctness probability that a free voter supports alternative~1 and the pairwise correlation among free voters. Let $X$ denote the number of free voters who vote for alternative~1 in stationarity and define $p:=\E[X]/n$; equivalently, $p$ is the marginal correctness probability that a uniformly chosen free voter supports alternative~1. We emphasize that the marginal correctness probability should not be interpreted as the accuracy of an independent private signal, as in the classical CJT. Here it is an endogenous vote propensity generated jointly by the organized influence environment and the peer interaction process, as made explicit by the expressions derived below.

The endogenous peer interaction process also shapes the dependence structure among voters. The pairwise correlation between distinct free voters measures this dependence directly: positive correlation means that two voters agree more often than they would under independence with the same marginal correctness probability, whereas negative correlation means that they disagree more often than they would under that benchmark. Both the marginal correctness probability and the pairwise vote correlation will play a central role when majority correctness is evaluated analytically and when strict majority correctness is compared across sparse interaction networks.

\medskip

\noindent The next corollary gives closed forms for both the marginal correctness probability $p$ and the stationary pairwise correlation between distinct free voters.

\begin{corollary}
\label{cor:moments-corr}
Under the assumptions of Theorem~\ref{thm:stationary-binary-contrarian}, define

\[
Y_i:=
\begin{cases}
1, & \text{if free voter $i$ votes for the correct alternative~$1$ in stationarity},\\[4pt]
0, & \text{if free voter $i$ votes for alternative~$2$ (the incorrect alternative) in stationarity}.
\end{cases}
\]
Let
\[
X:=\sum_{i=1}^n Y_i
\]
denote the number of free voters supporting the correct alternative~$1$ in stationarity.

\smallskip

\noindent\emph{(i) Marginal correctness probability.} In stationarity, the marginal correctness probability $p:=\Pp(Y_i=1)$ satisfies

\begin{equation}
\label{eq:p-mean}
p=\frac{r\alpha_1+(1-r)(n-1+\alpha_2)}{\alpha_1+\alpha_2+2(1-r)(n-1)}.
\end{equation}
Equivalently, $\E[X]=np$.

\smallskip
\noindent\emph{(ii) Pairwise correlation.}
For any two distinct free voters $i\neq j$,
\begin{equation}
\label{eq:rho}
\Corr(Y_i,Y_j)=
\begin{cases}
0, & r=\tfrac12,\\[6pt]
\dfrac{2r-1}{\alpha_1+\alpha_2+2n-3-2r(n-2)}, & r\neq\tfrac12.
\end{cases}
\end{equation}
In particular, for $n\ge 2$ and $\alpha_1,\alpha_2>0$, the correlation is positive iff $r>\tfrac12$.
\end{corollary}

The proof is provided in ESM Section~A.2.

Equation~\eqref{eq:p-mean} allows us to interpret the condition under which alternative~1 is favored at the individual level, meaning that the marginal correctness probability satisfies $p>\tfrac12$, in terms of the interaction between the relative influence of the organized advocacy camps and the behavioral response of free voters. Subtracting one half from both sides of Equation~\eqref{eq:p-mean} gives
\begin{equation}
\label{eq:effective-direction-main}
p-\frac12
=
\frac{(2r-1)(\alpha_1-\alpha_2)}
{2\bigl[\alpha_1+\alpha_2+2(1-r)(n-1)\bigr]}.
\end{equation}
The denominator in Equation~\eqref{eq:effective-direction-main} is strictly positive. Hence whether $p$ lies above, at, or below one half is determined entirely by the numerator. The factor $\alpha_1-\alpha_2$ is the \emph{raw camp imbalance}, while the product
\[
\Delta:=(2r-1)(\alpha_1-\alpha_2)
\]
is the \emph{effective directional bias}. Thus, a randomly selected post-interaction free voter is more likely than not to support the public-interest alternative~1, $p>\tfrac12$, if and only if $\Delta>0$; $p=\tfrac12$ if and only if $\Delta=0$; and $p<\tfrac12$ if and only if $\Delta<0$. In particular, $\alpha_1>\alpha_2$ alone does not imply that the post-interaction environment favors alternative~1: the camp ordering and the response regime must be considered jointly.

Table~\ref{tab:directional-cases} summarizes how the behavioral response and the ordering of the advocacy camps' effective influence weights jointly determine the sign of the effective directional bias $\Delta$ and, consequently, which alternative is favored at the individual level. Four possibilities are shown. If the electorate is conformity dominant, $r>\tfrac12$, and the public-interest camp is stronger, $\alpha_1>\alpha_2$, then the public-interest camp's influence advantage is transmitted into a greater individual probability of supporting the public-interest alternative. If the electorate is conformity dominant but the rent-seeking camp is stronger, $\alpha_1<\alpha_2$, then the rent-seeking camp's influence advantage makes the rent-generating alternative more likely to be supported by a post-interaction voter. If the electorate is opposition dominant, $r<\tfrac12$, and the public-interest camp is stronger, $\alpha_1>\alpha_2$, then the public-interest camp's influence advantage is reversed by the tendency to oppose encountered votes, so the stronger public-interest campaign can backfire and leave the rent-generating alternative favored at the individual level. Finally, if the electorate is opposition dominant and the rent-seeking camp is stronger, $\alpha_1<\alpha_2$, then opposition reverses the rent-seeking camp's influence advantage and leaves the public-interest alternative favored at the individual level. When $r=\tfrac12$ or $\alpha_1=\alpha_2$, $p=\tfrac12$.

\begin{table}[!htbp]
\centering
\small
\setlength{\tabcolsep}{6pt}
\renewcommand{\arraystretch}{1.18}
\caption{Directional implications of behavioral response and advocacy-camp influence.}
\label{tab:directional-cases}
\begin{tabularx}{\textwidth}{@{}>{\raggedright\arraybackslash}p{0.20\textwidth}
                                >{\raggedright\arraybackslash}p{0.20\textwidth}
                                >{\centering\arraybackslash}p{0.10\textwidth}
                                >{\raggedright\arraybackslash}X@{}}
\toprule
\textbf{Behavioral response} &
\textbf{Stronger camp} &
\textbf{Sign of $\Delta$} &
\textbf{Marginal correctness after interaction} \\
\midrule
Conformity dominant, $r>\tfrac12$ & Public-interest, $\alpha_1>\alpha_2$ & $+$ & $p>\tfrac12$: public-interest alternative favored \\
\addlinespace[2pt]
Conformity dominant, $r>\tfrac12$ & Rent-seeking, $\alpha_1<\alpha_2$ & $-$ & $p<\tfrac12$: rent-generating alternative favored \\
\addlinespace[2pt]
Opposition dominant, $r<\tfrac12$ & Public-interest, $\alpha_1>\alpha_2$ & $-$ & $p<\tfrac12$: rent-generating alternative favored \\
\addlinespace[2pt]
Opposition dominant, $r<\tfrac12$ & Rent-seeking, $\alpha_1<\alpha_2$ & $+$ & $p>\tfrac12$: public-interest alternative favored \\
\bottomrule
\end{tabularx}
\end{table}

Equation~\eqref{eq:rho} shows that the behavioral response also determines the sign of the endogenous dependence among decision makers: a conformity-dominant electorate ($r>\tfrac12$) generates positive pairwise vote correlation among free voters, whereas an opposition-dominant electorate ($r<\tfrac12$) generates negative pairwise correlation. At $r=\tfrac12$, the pairwise correlation is zero.

\subsection{The zealot--contrarian voter model on Erd\H{o}s--R\'enyi networks}
\label{voter-er}

The fully mixed model assumes that every free voter can communicate directly with every other free voter. We now allow communication among free voters to be local while keeping the organized advocacy camps globally accessible. In actual legislative, regulatory, committee, or citizen settings, decision makers typically communicate repeatedly with a limited set of colleagues through professional, institutional, or social ties rather than directly with every other member of the decision-making body. We represent this local communication structure by an Erd\H{o}s--R\'enyi (ER) graph $G\!\left(n,d/(n-1)\right)$ on the $n$ free voters: each pair of free voters is connected independently with probability $d/(n-1)$, so $d$ is the expected number of other free voters who are neighbors of a given free voter. The set of these connections remains fixed throughout the modeled period before the final vote, while every free voter remains connected to all committed influence sources (zealots). As before, $\alpha_1$ and $\alpha_2$ may be non-integer effective influence weights.

As in Section~\ref{voter-two}, let $X_t\in\{0,1,\dots,n\}$ denote the number of free voters currently supporting the correct alternative~$1$ (so $n-X_t$ support alternative~$2$). At each time step, a free node is selected uniformly at random. With probability $\ell\in[0,1)$ it retains its current vote, and with probability $1-\ell$ it samples \emph{uniformly from its neighbors} (free or zealot). If the sampled neighbor supports alternative $s\in\{1,2\}$, then the updating voter
copies $s$ with probability $r$ and switches to $3-s$ with probability $1-r$.

Fix $k$ and condition on $X_t=k$; for readability, we suppress this conditioning throughout. Under an ER mean-field approximation, we replace the composition of a focal voter's free-neighbor set by its expectation. Thus, for a focal voter in state~$2$, the expected fraction of free neighbors in state~$1$ is approximately $k/(n-1)$, whereas for a focal voter already in state~$1$ the corresponding fraction is approximately $(k-1)/(n-1)$, since the focal voter itself is excluded. Because the actual neighbor draw includes both free neighbors and globally connected zealots, it is convenient to introduce explicit sampling probabilities. In particular,
$\Pp\bigl(2\ \text{samples}\ 1\bigr)$ denotes the probability that a focal free voter currently holding alternative~$2$ samples a neighbor (free or zealot) holding alternative~$1$, and
$\Pp\bigl(1\ \text{samples}\ 1\bigr)$ denotes the analogous probability when the focal voter currently holds alternative~$1$. Under the ER mean-field approximation, these sampling probabilities are approximated by
\begin{equation}
\label{eq:er-s1}
\begin{aligned}
\Pp\bigl(2\ \text{samples}\ 1\bigr)
&\approx \frac{d\,\frac{k}{n-1}+\alpha_1}{d+\alpha_1+\alpha_2},\\
\Pp\bigl(1\ \text{samples}\ 1\bigr)
&\approx \frac{d\,\frac{k-1}{n-1}+\alpha_1}{d+\alpha_1+\alpha_2}.
\end{aligned}
\end{equation}

It is convenient to rewrite \eqref{eq:er-s1} in complete graph form by introducing the \emph{rescaled effective influence parameters}
\begin{equation}
\label{eq:alpha-eff}
\alpha_1^{\mathrm{eff}}:=\frac{n-1}{d}\,\alpha_1,
\qquad
\alpha_2^{\mathrm{eff}}:=\frac{n-1}{d}\,\alpha_2,
\qquad
\alpha_0^{\mathrm{eff}}:=\alpha_1^{\mathrm{eff}}+\alpha_2^{\mathrm{eff}}.
\end{equation}
Here $\alpha_1^{\mathrm{eff}}$ and $\alpha_2^{\mathrm{eff}}$ refer specifically to the parameters of the complete graph representation induced by the ER rescaling; the original $\alpha_1$ and $\alpha_2$ retain their substantive interpretation as the advocacy camps' effective influence weights in the ER network.

Then \eqref{eq:er-s1} becomes
\begin{equation}
\label{eq:er-s1-eff}
\begin{aligned}
\Pp\bigl(2\ \text{samples}\ 1\bigr)
&\approx \frac{k+\alpha_1^{\mathrm{eff}}}{(n-1)+\alpha_0^{\mathrm{eff}}},\\
\Pp\bigl(1\ \text{samples}\ 1\bigr)
&\approx \frac{k-1+\alpha_1^{\mathrm{eff}}}{(n-1)+\alpha_0^{\mathrm{eff}}}.
\end{aligned}
\end{equation}

Given a sampled neighbor, the contrarian channel implies
\[
\Pp(\text{adopt $1$}\mid \text{sample has $1$})=r,
\qquad
\Pp(\text{adopt $1$}\mid \text{sample has $2$})=1-r.
\]
Hence, the probability that a focal voter in state~$2$ \emph{adopts} alternative~$1$ (i.e., updates from $2$ to $1$) is
\begin{equation}
\label{eq:er-u1}
\begin{aligned}
\Pp\bigl(2\ \text{adopts}\ 1\bigr)
&:= r\,\Pp\bigl(2\ \text{samples}\ 1\bigr) \\
&\quad +(1-r)\Bigl(1-\Pp\bigl(2\ \text{samples}\ 1\bigr)\Bigr) \\
&= (1-r)+(2r-1)\,\Pp\bigl(2\ \text{samples}\ 1\bigr),
\end{aligned}
\end{equation}
while the probability that a focal voter in state~$1$ switches to alternative~$2$ (i.e., updates from $1$ to $2$) is
\begin{equation}
\label{eq:er-u2}
\begin{aligned}
\Pp\bigl(1\ \text{adopts}\ 2\bigr)
&:= r\Bigl(1-\Pp\bigl(1\ \text{samples}\ 1\bigr)\Bigr) \\
&\quad +(1-r)\,\Pp\bigl(1\ \text{samples}\ 1\bigr) \\
&= r-(2r-1)\,\Pp\bigl(1\ \text{samples}\ 1\bigr).
\end{aligned}
\end{equation}
Let $Q^{\mathrm{ER}}$ denote the social-update kernel (set $\ell=0$). Since one free node is updated per step, the induced ER mean-field chain for $X_t$ is birth--death with
\begin{equation}
\label{eq:er-Q-bd}
\begin{aligned}
Q^{\mathrm{ER}}_{k,k+1} &= \frac{n-k}{n}\,\Pp\bigl(2\ \text{adopts}\ 1\bigr),\\
Q^{\mathrm{ER}}_{k,k-1} &= \frac{k}{n}\,\Pp\bigl(1\ \text{adopts}\ 2\bigr),\\
Q^{\mathrm{ER}}_{k,k}   &= 1-Q^{\mathrm{ER}}_{k,k+1}-Q^{\mathrm{ER}}_{k,k-1}.
\end{aligned}
\end{equation}
Substituting \eqref{eq:er-s1-eff} into \eqref{eq:er-u1}--\eqref{eq:er-u2} yields the explicit complete graph form
\begin{align}
\label{eq:er-Q-closed-up}
Q^{\mathrm{ER}}_{k,k+1}
&\approx \frac{n-k}{n}\cdot
\frac{r(k+\alpha_1^{\mathrm{eff}})+(1-r)(n-k-1+\alpha_2^{\mathrm{eff}})}
{(n-1)+\alpha_0^{\mathrm{eff}}},
\\
\label{eq:er-Q-closed-down}
Q^{\mathrm{ER}}_{k,k-1}
&\approx \frac{k}{n}\cdot
\frac{r(n-k+\alpha_2^{\mathrm{eff}})+(1-r)(k-1+\alpha_1^{\mathrm{eff}})}
{(n-1)+\alpha_0^{\mathrm{eff}}}.
\end{align}

Comparing \eqref{eq:er-Q-closed-up}--\eqref{eq:er-Q-closed-down}
with the $\ell=0$ versions of \eqref{eq:P_up_contrarian}--\eqref{eq:P_down_contrarian} shows that, under the ER mean-field closure, the induced count dynamics for $X_t$ have the same algebraic form as the fully mixed (complete graph) dynamics after the parameter substitution
\[
(\alpha_1,\alpha_2)\mapsto(\alpha_1^{\mathrm{eff}},\alpha_2^{\mathrm{eff}}),
\qquad
(\alpha_1^{\mathrm{eff}},\alpha_2^{\mathrm{eff}})\ \text{given by \eqref{eq:alpha-eff}.}
\]
Since the full-step kernel satisfies $P^{\mathrm{ER}}=\ell I+(1-\ell)Q^{\mathrm{ER}}$, the stationary distribution is again independent of $\ell$. Consequently, within the ER mean-field approximation, all stationary quantities obtained from the fully mixed (complete graph) model by evaluating them at the rescaled effective influence parameters in Equation~\eqref{eq:alpha-eff} carry over to the ER case. In particular, the stationary distribution of $X$ under this approximation is given by \eqref{eq:pi-binary-contrarian} with $(\alpha_1,\alpha_2)$ replaced by $(\alpha_1^{\mathrm{eff}},\alpha_2^{\mathrm{eff}})$ and reduces to $\mathrm{Binomial}(n,\tfrac12)$ when $r=\tfrac12$.

For $r\neq\tfrac12$, we obtain from Equation~\eqref{eq:def-theta-beta_maintext}
\[
\begin{aligned}
\theta^{\mathrm{ER}} &:=\frac{r\alpha_1^{\mathrm{eff}}+(1-r)(n-1+\alpha_2^{\mathrm{eff}})}{a},\\
\beta^{\mathrm{ER}}  &:=\frac{(1-r)\alpha_1^{\mathrm{eff}}+r(n-1+\alpha_2^{\mathrm{eff}})}{a}-n+1,
\end{aligned}
\]
where $a=2r-1$. Therefore, the stationary distribution for the ER network is approximately
\[
\begin{aligned}
\Pp(X=k) &\approx \binom{n}{k}\,
\frac{(\theta^{\mathrm{ER}})_k\,(\beta^{\mathrm{ER}})_{n-k}}
{(\theta^{\mathrm{ER}}+\beta^{\mathrm{ER}})_n},
\qquad k=0,1,\dots,n.
\end{aligned}
\]
Likewise, the pairwise correlation between two distinct free voters in the ER network can be approximated by substituting $(\alpha_1^{\mathrm{eff}},\alpha_2^{\mathrm{eff}})$ into the complete graph expression \eqref{eq:rho}; in particular, for $r\neq\tfrac12$, we obtain
\begin{equation}
\label{corr_er}
\Corr(Y_i,Y_j)\ \approx\ \frac{2r-1}{\alpha_1^{\mathrm{eff}}+\alpha_2^{\mathrm{eff}}+2n-3-2r(n-2)}.
\end{equation}
Equation~\eqref{corr_er} provides a simple analytic prediction for pairwise vote correlation on the ER network. In Section~\ref{simulations}, we assess this prediction and use it as a mean-field benchmark for the other sparse and structured networks considered there. Beyond this direct comparison, pairwise vote correlation serves as an explanatory mechanism for differences in majority correctness across network topologies. More broadly, the mean-field approximation developed in this section, together with the simulations reported in this paper and the ESM, suggests that much of the analytical insight obtained for fully mixed electorates carries over, after the appropriate rescaling of organized influence, to more complex peer-communication structures. Within the network families and parameter ranges examined, the fully connected analysis therefore provides not only an analytically tractable baseline but also a useful guide to majority-correctness behavior on richer network structures.

\section{Strict majority correctness}
\label{majority}

This section makes two conceptually different comparisons. The first asks how the probability that the electorate selects the correct alternative by strict majority rule at the end of the influence process compares with the probability that a randomly selected post-interaction free voter supports the correct alternative. If such a voter is more likely than not to support the public-interest alternative, does majority rule further increase the likelihood that the public-interest alternative is selected? Conversely, if such a voter is more likely than not to support the rent-generating alternative, does majority rule further increase the likelihood that the rent-generating alternative is selected? The second asks how peer interaction changes majority correctness relative to a benchmark in which voters remain exposed to the same organized advocacy camps but do not influence one another. These comparisons answer different questions. The first evaluates the effect of majority aggregation given the voting tendencies that emerge after the influence process, whereas the second evaluates the effect of peer interaction while holding exposure to the organized advocacy camps fixed.

\subsection{A finite electorate Condorcet-type inequality on fully mixed populations}
\label{sec:majority-complete-finite}

Classical versions of the CJT compare a majority with an independently competent voter. Here the free votes are generated by influence from the organized advocacy camps and by peer communication and are generally dependent in stationarity. The first benchmark is therefore the stationary marginal correctness probability of a single free voter after the influence process, rather than an exogenous private-signal accuracy. If $X$ denotes the stationary number of free voters supporting alternative~1, this benchmark is

\[
p=\frac{\E[X]}{n},
\]
which is exactly the marginal correctness probability in Equation~\eqref{eq:p-mean}. The corresponding strict majority correctness probability is
\[
M_n:=\Pp\!\left(X\ge \frac{n+1}{2}\right)
\]
for odd $n$.

The question is whether majority rule amplifies the post-interaction tendency toward the alternative that is more likely to be supported by a randomly selected free voter, with the direction of that tendency determined, as shown in Section~\ref{voter-moments}, by the sign of the effective directional bias $\Delta$. Specifically, when $\Delta>0$ and hence $p>\tfrac12$, does $M_n$ exceed $p$, and when $\Delta<0$ and hence $p<\tfrac12$, does $M_n$ fall below $p$? This comparison concerns majority aggregation after the pre-vote interaction process involving influence from the organized advocacy camps and peer communication has taken place; it does not imply that the preceding influence process discovered the correct alternative from private evidence.

\begin{figure}[!htbp]
\centering

\includegraphics[width=0.49\textwidth]{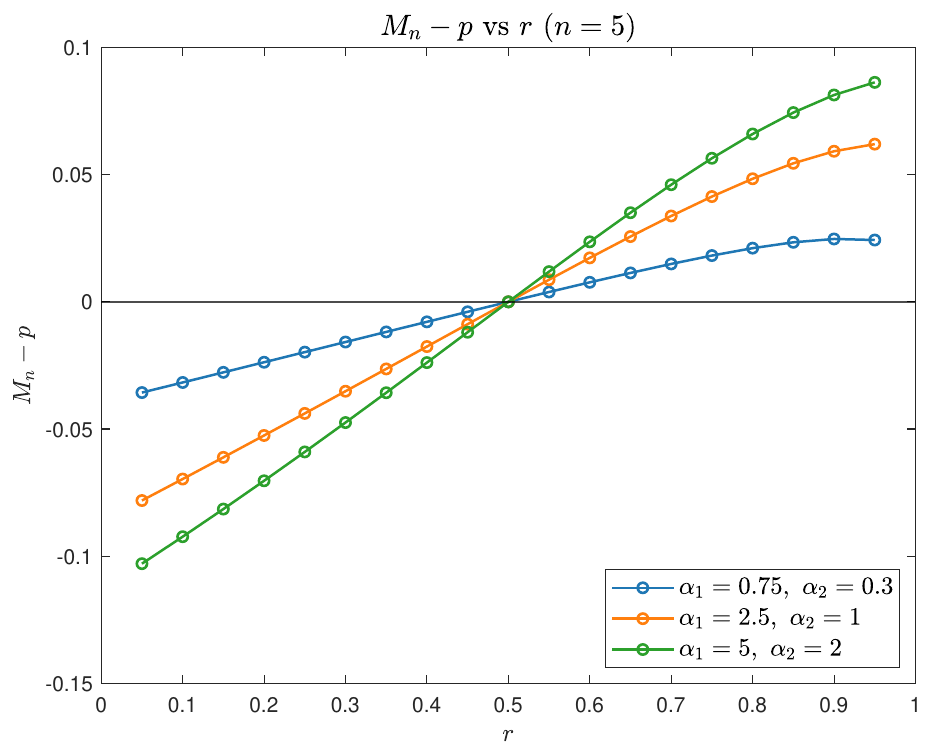}
\hfill
\includegraphics[width=0.49\textwidth]{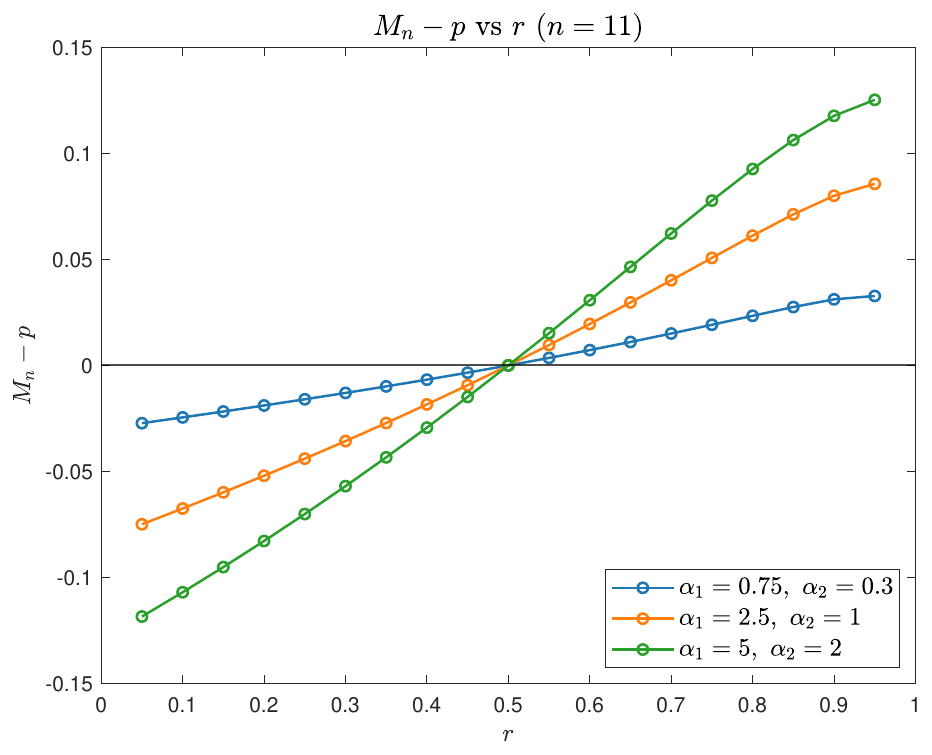}

\vspace{-0.35em}

\includegraphics[width=0.49\textwidth]{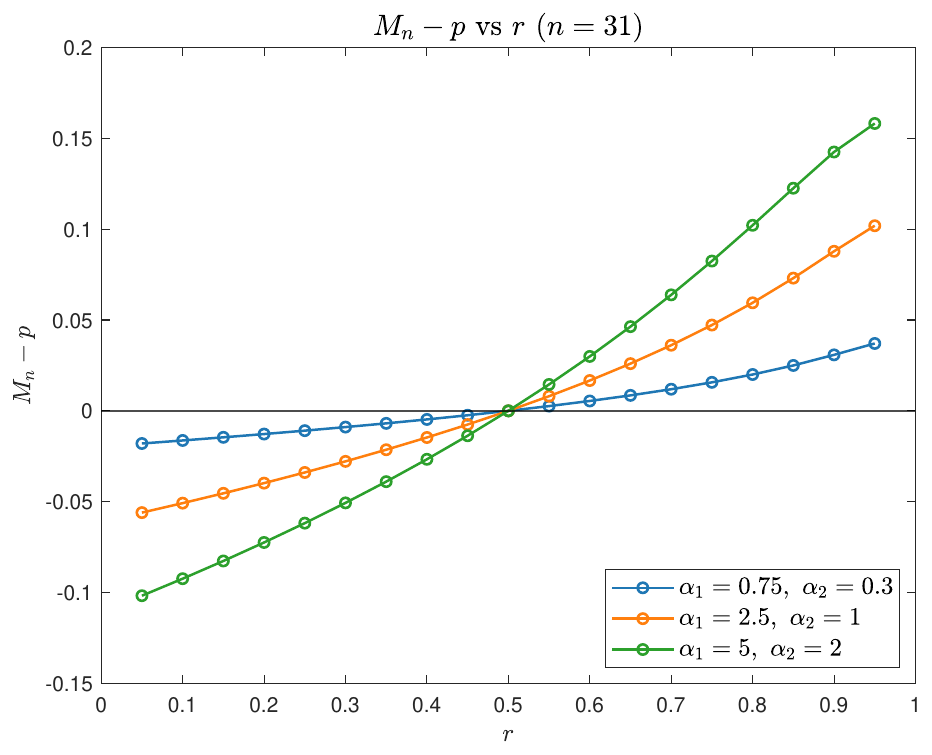}
\hfill
\includegraphics[width=0.49\textwidth]{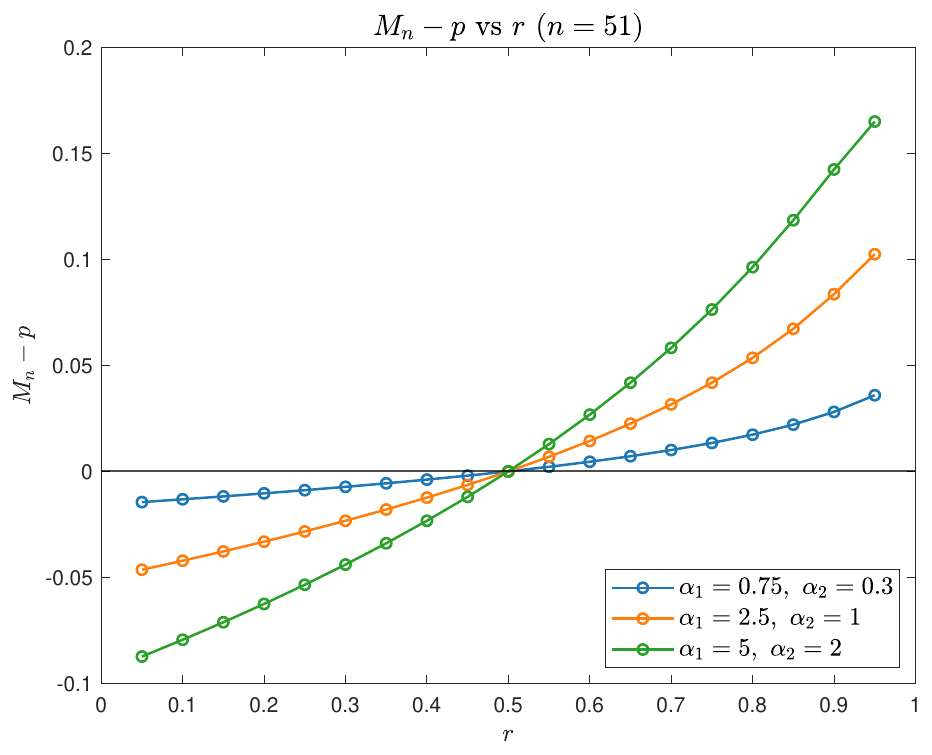}

\caption{Numerical illustration of the finite electorate Condorcet-type comparison on the complete graph.
Each panel plots $M_n-p$ against $r$, computed from the closed-form stationary law, for fixed odd
$n\in\{5,11,31,51\}$ and for the three parameter pairs
$(\alpha_1,\alpha_2)=(0.75,0.3)$, $(2.5,1)$, and $(5,2)$.
The parameter choices are intended only to sample low, intermediate, and higher levels of the effective influence weights, motivated by the qualitative regime changes identified in earlier mixed-zealotry work \citep{chinellato2015,braha_deaguiar2017}.
Because $\alpha_1>\alpha_2$, the sign of $p-\tfrac12$ coincides with the sign of $r-\tfrac12$,
so the right half of each panel corresponds to $p>\tfrac12$.
Across the plotted range, $M_n-p$ is positive when $p>\tfrac12$ and negative when $p<\tfrac12$.
The gap also increases with the effective influence weights. Unlike in the classical CJT, however, the majority advantage $M_n-p$ need not increase monotonically with electorate size. ESM Sections~B and~C extend this numerical illustration to a broader range of model parameters.}
\label{fig:Mn_minus_p_vs_r_combined}
\end{figure}

Before turning to the theorem, Fig.~\ref{fig:Mn_minus_p_vs_r_combined} provides a numerical illustration. For odd $n$, it plots $M_n-p$ as a function of $r$ for $n\in\{5,11,31,51\}$ and for three representative pairs $(\alpha_1,\alpha_2)$. These parameter choices are not intended as an exhaustive exploration; rather, they were selected to span low, intermediate, and higher levels of the effective influence weights, guided by earlier results for the special case $r=1$, where mixed zealotry was shown to generate qualitatively different stationary laws, including a flat distribution at $\alpha_1=\alpha_2=1$ and increasingly concentrated unimodal behavior for larger values \citep{chinellato2015}. Accordingly, $(\alpha_1,\alpha_2)=(0.75,0.3)$ corresponds to a low influence regime below those thresholds, $(2.5,1)$ to an intermediate near-threshold regime, and $(5,2)$ to a higher influence regime. ESM Sections~B and~C provide substantially broader numerical illustrations and robustness analyses across the model's parameter space.

Moreover, by Equation~\eqref{eq:effective-direction-main},
\[
p-\frac12
=
\frac{(2r-1)(\alpha_1-\alpha_2)}
{2\bigl[\alpha_1+\alpha_2+2(1-r)(n-1)\bigr]},
\]
so for the cases shown, where $\alpha_1>\alpha_2$, we have $p>\tfrac12$ if and only if $r>\tfrac12$.
The plots therefore make the theoretical comparison visually transparent: across the plotted range, $M_n-p$ is positive whenever $p>\tfrac12$ and negative whenever $p<\tfrac12$. They also suggest that, over the parameter range shown, the majority advantage $M_n-p$ becomes larger as the effective influence weights increase. In contrast to the classical CJT, the majority advantage $M_n-p$ need not increase monotonically as the electorate size $n$ grows.

The following theorem formalizes one of the paper's central results by establishing, for the fully mixed model, the finite-electorate analogue of the nonasymptotic comparison in the classical CJT.

\begin{theorem}
\label{thm:majority-complete-finite}
Assume the binary fully mixed model of
Theorem~\ref{thm:stationary-binary-contrarian}, and let
\[
n=2s+1,
\qquad s\ge 1,
\]
so that $n\ge3$ is odd. Let
\[
p:=\frac{\E[X]}{n}
\]
denote the stationary marginal correctness probability of a uniformly chosen free voter, and let
\[
M_n:=\Pp(X\ge s+1)
\]
denote the strict majority correctness probability for alternative~$1$. Recall from Section~\ref{voter-moments} that the effective directional bias is
\[
\Delta:=(2r-1)(\alpha_1-\alpha_2),
\]
and Equation~\eqref{eq:effective-direction-main} implies that $\Delta$ and $p-\tfrac12$ have the same sign. Then
\[
\begin{cases}
\dfrac12<p<M_n, & \Delta>0\quad\text{(equivalently, }p>\dfrac12\text{)},\\[6pt]
M_n=p=\dfrac12, & \Delta=0\quad\text{(equivalently, }p=\dfrac12\text{)},\\[6pt]
M_n<p<\dfrac12, & \Delta<0\quad\text{(equivalently, }p<\dfrac12\text{)}.
\end{cases}
\]
Equivalently, whenever $\Delta\neq0$ (and hence $p\neq\tfrac12$), strict majority correctness lies farther from one half than the marginal correctness probability $p$, on the same side of one half:
\[
\operatorname{sgn}\!\left(M_n-\frac12\right)
=
\operatorname{sgn}\!\left(p-\frac12\right)
=
\operatorname{sgn}(\Delta),
\qquad
\left|M_n-\frac12\right|>
\left|p-\frac12\right|.
\]
\end{theorem}

The direct proof is provided in ESM Section~A.3.1. ESM Section~A.3.2 gives an alternative proof through the P\'olya--Eggenberger family studied by \citet{berg1993condorcet}.

Theorem~\ref{thm:majority-complete-finite} shows that majority rule amplifies the deviation of the post-interaction marginal correctness probability $p$ from one half, in the direction indicated by $\Delta$. Table~\ref{tab:majority-individual-summary} summarizes the implication of Theorem~\ref{thm:majority-complete-finite} for the three possible signs of the effective directional bias. When $\Delta>0$, we have $p>\tfrac12$ and $M_n>p$, so the strict majority vote is more likely to select the correct alternative than a randomly selected post-interaction free voter. When $\Delta=0$, both probabilities equal one half. When $\Delta<0$, we have $p<\tfrac12$ and $M_n<p$, so the strict majority vote is even less likely than that voter to select the correct alternative. This distinction is politically important. If the organized influence and peer interaction process leaves a post-interaction free voter more likely to support the public-interest alternative, majority rule reinforces that favorable tendency. If it instead leaves a post-interaction free voter more likely to support the rent-generating alternative, majority rule magnifies rather than repairs the agency problem. We next distinguish this majority aggregation result from the effect of peer communication itself by comparing the interacting model with a no-peer-interaction benchmark that preserves exposure to the same organized advocacy camps.

\begin{table}[!htbp]
\centering
\small
\setlength{\tabcolsep}{6pt}
\renewcommand{\arraystretch}{1.18}
\caption{Summary of the finite-electorate majority-versus-individual comparison in Theorem~\ref{thm:majority-complete-finite}.}
\label{tab:majority-individual-summary}
\begin{tabularx}{\textwidth}{@{}>{\raggedright\arraybackslash}p{0.27\textwidth}
                                >{\centering\arraybackslash}p{0.17\textwidth}
                                >{\centering\arraybackslash}p{0.21\textwidth}
                                >{\raggedright\arraybackslash}X@{}}
\toprule
\textbf{Effective environment} &
\textbf{Marginal correctness} &
\textbf{Majority correctness} &
\textbf{Effect of majority rule} \\
\midrule
Public-interest alternative favored, $\Delta>0$ & $p>\tfrac12$ & $M_n>p>\tfrac12$ & Reinforces the favorable tendency \\
\addlinespace[2pt]
Neutral, $\Delta=0$ & $p=\tfrac12$ & $M_n=\tfrac12$ & No directional effect \\
\addlinespace[2pt]
Rent-generating alternative favored, $\Delta<0$ & $p<\tfrac12$ & $M_n<p<\tfrac12$ & Reinforces the adverse tendency \\
\bottomrule
\end{tabularx}
\end{table}

\FloatBarrier 
\subsection{Comparison with a no-peer-interaction benchmark}
\label{sec:majority-no-peer-interaction}

Theorem~\ref{thm:majority-complete-finite} compares the strict majority correctness probability with the marginal correctness probability of a randomly selected free voter after the influence process has already occurred. The present comparison asks a different question: what is the effect of horizontal interaction among free voters, holding their external exposure fixed? We therefore define a counterfactual setting in which free voters do not interact with one another but remain exposed to the same organized advocacy camps, and call it the \emph{no-peer-interaction benchmark}. This benchmark retains organized influence and therefore does not represent complete isolation. Free voters continue to update their vote intentions in response to the influence of the organized advocacy camps, but they do not transmit those vote intentions to one another. The comparison removes only influence among free voters and thereby isolates the additional dependence produced by peer communication.

In the no-peer-interaction benchmark, all edges among free voters are removed, while each free voter remains connected to all zealots. Let $X^{\mathrm{NP}}$ denote the stationary number of free voters supporting the correct alternative~1, where the superscript ``NP'' is used throughout the paper to denote the absence of peer interaction. Since a free voter then samples only zealots, its stationary marginal correctness probability is

\begin{equation}
\label{eq:p-NP}
p^{\mathrm{NP}}
=
\frac{r\alpha_1+(1-r)\alpha_2}{\alpha_1+\alpha_2}
=
\frac12+\frac{(2r-1)(\alpha_1-\alpha_2)}{2(\alpha_1+\alpha_2)},
\end{equation}
and the free voters are independent in stationarity. Hence
\begin{equation}
\label{eq:XNP-law}
X^{\mathrm{NP}}\sim \mathrm{Binomial}\!\left(n,p^{\mathrm{NP}}\right).
\end{equation}
For odd $n=2s+1$, define the corresponding strict majority correctness probability by
\begin{equation}
\label{eq:MnNP-def}
M_n^{\mathrm{NP}}
:=
\Pp\!\left(X^{\mathrm{NP}}\ge s+1\right).
\end{equation}

\medskip
\noindent\textbf{Marginal correctness comparison.}
Before comparing the strict majority correctness probabilities $M_n$ and $M_n^{\mathrm{NP}}$, we first compare the marginal correctness probabilities $p$ and $p^{\mathrm{NP}}$ in the settings with and without peer interaction. The comparison between these marginal correctness probabilities is most clearly organized by the effective directional bias $\Delta=(2r-1)(\alpha_1-\alpha_2)$. Equations~\eqref{eq:p-NP} and \eqref{eq:p-mean} imply
\begin{align}
p^{\mathrm{NP}}-\frac12
&=
\frac{\Delta}{2(\alpha_1+\alpha_2)},
\label{eq:pNP-centered-main}\\
p-\frac12
&=
\lambda\left(p^{\mathrm{NP}}-\frac12\right),
\qquad
\lambda=
\frac{\alpha_1+\alpha_2}
{\alpha_1+\alpha_2+2(1-r)(n-1)}\in(0,1].
\label{eq:p-pNP-convex-main}
\end{align}
Equivalently, these relations can be summarized by the ordering
\begin{equation}
\label{eq:p-pNP-ordering-main}
\begin{cases}
\dfrac12<p\le p^{\mathrm{NP}}, & \Delta>0,\\[7pt]
p=p^{\mathrm{NP}}=\dfrac12, & \Delta=0,\\[7pt]
p^{\mathrm{NP}}\le p<\dfrac12, & \Delta<0.
\end{cases}
\end{equation}
For $\Delta\neq0$, the inequality comparing $p$ and $p^{\mathrm{NP}}$ is strict when $r<1$ and becomes an equality at $r=1$. Thus, peer interaction moves the marginal correctness probability $p$ closer to one half than $p^{\mathrm{NP}}$ when $r<1$, while at $r=1$ it leaves the marginal correctness probability unchanged but still changes the pairwise vote correlations among free voters. Because peer interaction also changes the joint vote distribution and hence the dependence among voters, the relation between the marginal correctness probabilities $p$ and $p^{\mathrm{NP}}$ alone does not determine the ordering of the two strict majority correctness probabilities $M_n$ and $M_n^{\mathrm{NP}}$. Nevertheless, Theorem~\ref{thm:majority-no-peer-interaction} below shows that an analogous movement toward one half occurs at the majority-correctness level.

\begin{figure}[!htbp]
\centering

\includegraphics[width=0.49\textwidth]{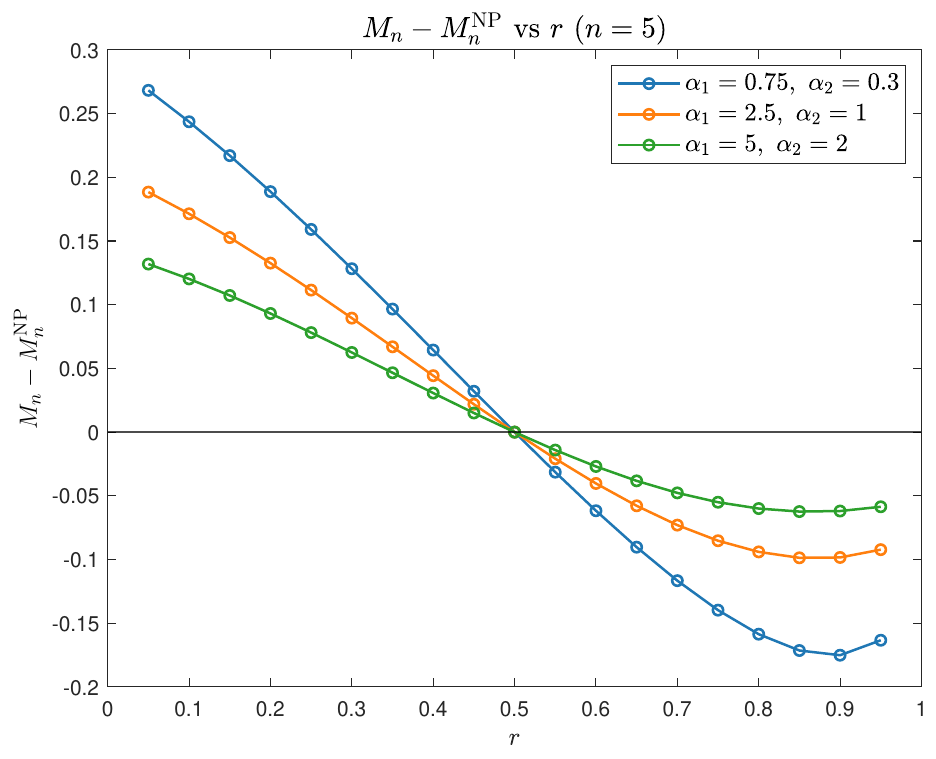}
\hfill
\includegraphics[width=0.49\textwidth]{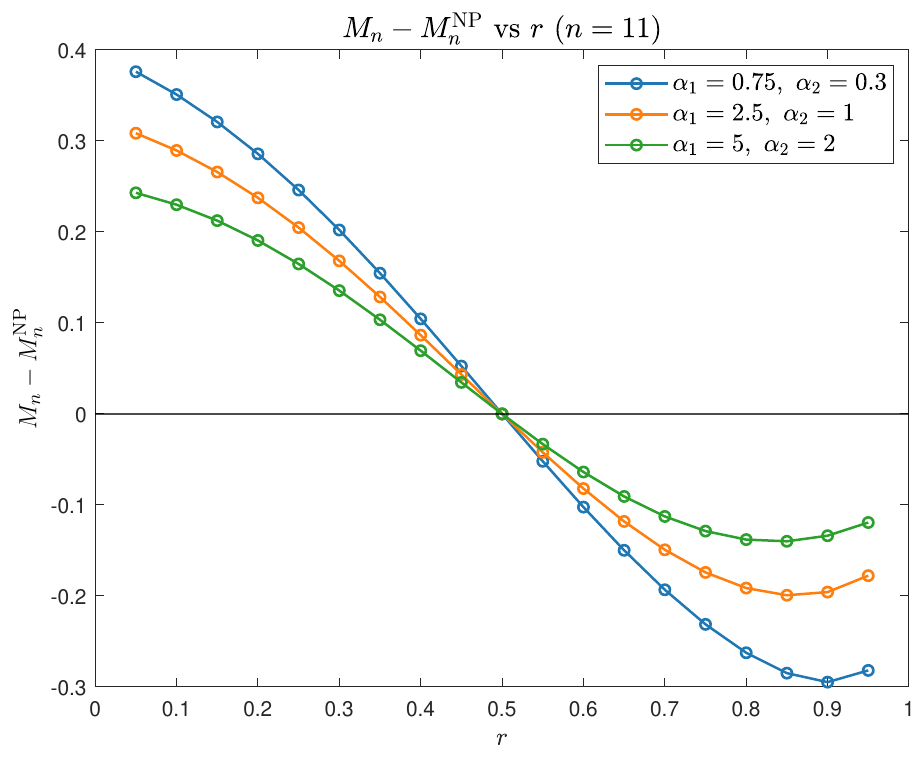}

\vspace{-0.35em}

\includegraphics[width=0.49\textwidth]{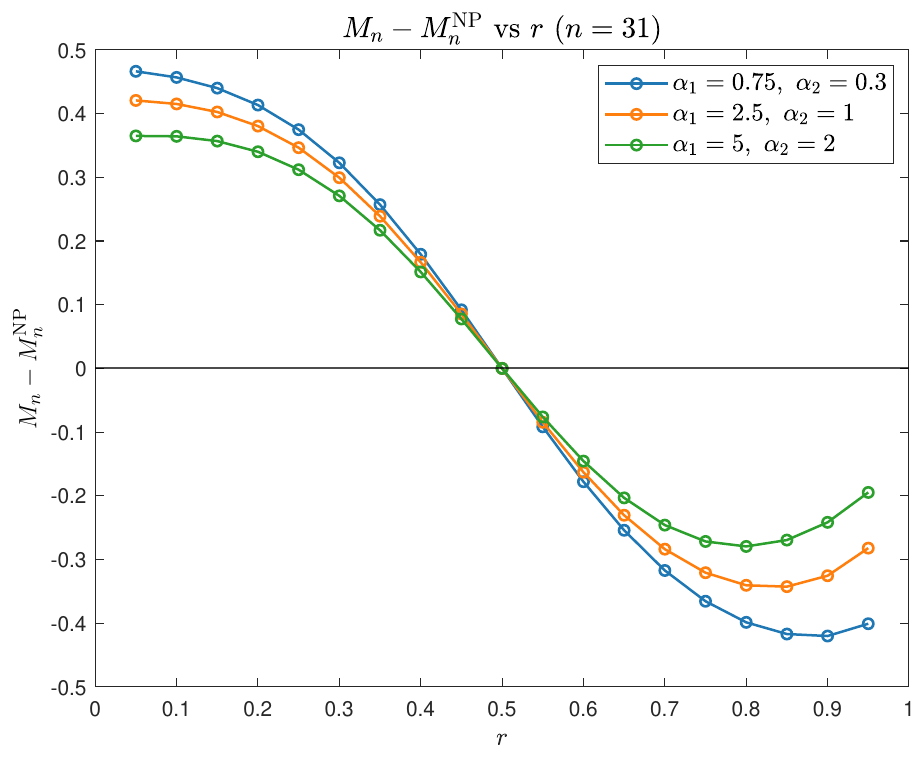}
\hfill
\includegraphics[width=0.49\textwidth]{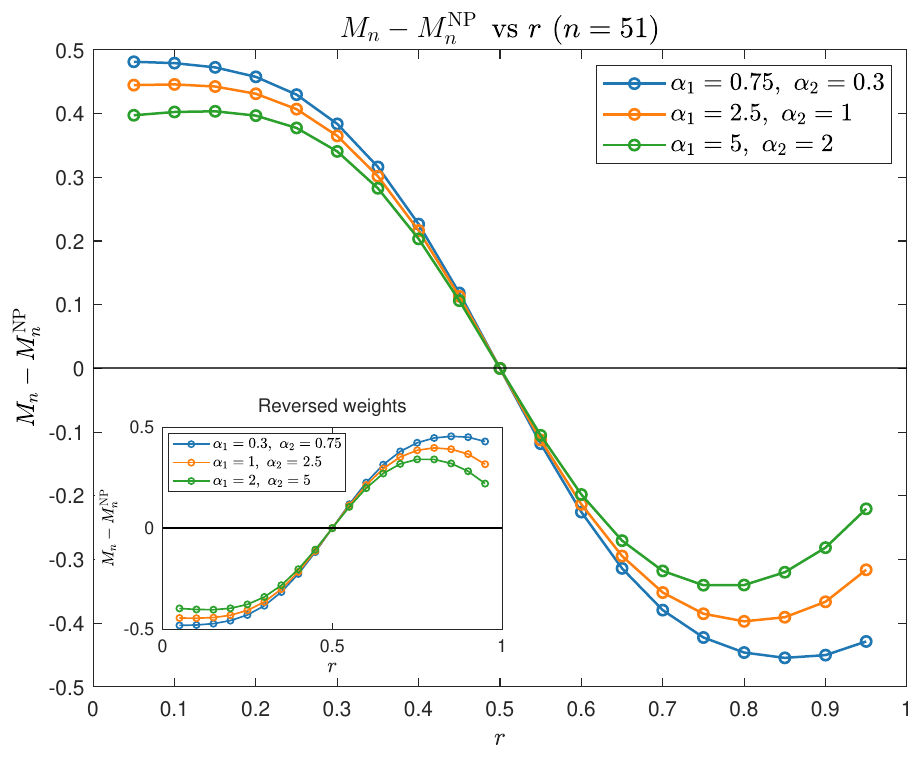}

\caption{Numerical illustration of the comparison between the peer interaction model and the no-peer-interaction benchmark on the complete graph. Each main plot shows $M_n-M_n^{\mathrm{NP}}$ against $r$, for fixed odd $n\in\{5,11,31,51\}$, using the same three parameter pairs as in Fig.~\ref{fig:Mn_minus_p_vs_r_combined}; see the discussion there for the rationale behind these choices. Because $\alpha_1>\alpha_2$ in the main plots, the effective directional bias $\Delta=(2r-1)(\alpha_1-\alpha_2)$ is positive on the right half of each main plot and negative on the left half. The inset in the $n=51$ panel reverses these weights to $(0.3,0.75)$, $(1,2.5)$, and $(2,5)$, with matching colors; the sign of $M_n-M_n^{\mathrm{NP}}$ reverses in each case. Accordingly, $M_n-M_n^{\mathrm{NP}}<0$ when the effective environment favors the correct alternative and $M_n-M_n^{\mathrm{NP}}>0$ when it favors the incorrect alternative. In the favorable region, the negative gap becomes more pronounced as $\alpha_1$ and $\alpha_2$ decrease, that is, when organized influence is weaker and peer influence among free voters is relatively more dominant. Over the plotted values, the difference is neither increasing nor decreasing monotonically with electorate size. ESM Sections~B and~C extend this comparison numerically to a broader range of model parameters.}
\label{fig:Mn_minus_MnNP_vs_r_combined}
\end{figure}

\medskip
\noindent\textbf{Majority correctness comparison.}
We now turn to the corresponding comparison between the strict majority correctness probabilities $M_n$ and $M_n^{\mathrm{NP}}$. Before stating the analytical result, Fig.~\ref{fig:Mn_minus_MnNP_vs_r_combined} provides a numerical illustration of the comparison between majority correctness with peer interaction and majority correctness in the no-peer-interaction benchmark. For odd $n$, the main plots show $M_n-M_n^{\mathrm{NP}}$ as a function of $r$ for $n\in\{5,11,31,51\}$ and for the same three representative pairs $(\alpha_1,\alpha_2)$ used in Fig.~\ref{fig:Mn_minus_p_vs_r_combined}. Because $\alpha_1>\alpha_2$ in these main plots, we again have $\Delta>0$ (equivalently, $p>\tfrac12$) if and only if $r>\tfrac12$. Thus, the right-hand side of each main plot in Fig.~\ref{fig:Mn_minus_MnNP_vs_r_combined}, where $\Delta>0$, corresponds to a conformity-dominant electorate, in which free voters are more likely to imitate than oppose an encountered position, whereas its left-hand side, where $\Delta<0$, corresponds to an opposition-dominant electorate, in which free voters are more likely to oppose than imitate an encountered position. The figure therefore makes the comparison visually transparent: throughout the plotted range, $M_n^{\mathrm{NP}}>M_n$ whenever $\Delta>0$ (equivalently, $p>\tfrac12$), whereas $M_n>M_n^{\mathrm{NP}}$ when $\Delta<0$ (equivalently, $p<\tfrac12$). It is also noteworthy that, on the right half of the plots, where free voters respond more conformistically than contrarily, the negative difference $M_n-M_n^{\mathrm{NP}}$ becomes more pronounced as $\alpha_1$ and $\alpha_2$ decrease, that is, as the advocacy camps' effective influence weights become smaller. Finally, over the values shown, the difference $M_n-M_n^{\mathrm{NP}}$ is neither increasing nor decreasing monotonically as the electorate size $n$ grows. The reversed ordering of the advocacy camps' effective influence weights, $\alpha_1<\alpha_2$, is illustrated in the inset of the $n=51$ panel of Fig.~\ref{fig:Mn_minus_MnNP_vs_r_combined}, explored more broadly in ESM Sections~B and~C, and analyzed in Theorem~\ref{thm:majority-no-peer-interaction} below.

The following theorem formalizes a central result of the paper: relative to the no-peer-interaction benchmark, peer interaction pushes the majority outcome toward a more even contest between the two alternatives. It therefore lowers majority correctness when the effective influence environment favors the public-interest alternative ($\Delta>0$), but raises majority correctness when that environment favors the rent-generating alternative ($\Delta<0$), although in the latter case a correct majority remains less likely than not.

\begin{theorem}
\label{thm:majority-no-peer-interaction}
Assume the binary fully mixed model of
Theorem~\ref{thm:stationary-binary-contrarian}, and let
\[
n=2s+1,
\qquad s\ge 1,
\]
so that $n\ge3$ is odd. Let $M_n$ denote the stationary strict-majority correctness probability on the complete graph, and let $M_n^{\mathrm{NP}}$ be the no-peer-interaction majority benchmark defined in \eqref{eq:MnNP-def}. Then
\[
\begin{cases}
\dfrac12<M_n<M_n^{\mathrm{NP}}, & \Delta>0,\\[7pt]
M_n=M_n^{\mathrm{NP}}=\dfrac12, & \Delta=0,\\[7pt]
M_n^{\mathrm{NP}}<M_n<\dfrac12, & \Delta<0,
\end{cases}
\]
where $\Delta=(2r-1)(\alpha_1-\alpha_2)$ is the effective directional bias. Consequently, whenever $\Delta\neq0$,
\begin{equation}
\label{eq:majority-attenuation-main}
\left|M_n-\frac12\right|
<
\left|M_n^{\mathrm{NP}}-\frac12\right|.
\end{equation}
\end{theorem}

The proof is provided in ESM Section~A.4. The proof uses the beta-mixture representation in the conformity-dominant regime, a reflected likelihood-ratio argument in the opposition-dominant regime, and symmetry under relabeling of the two alternatives.

Table~\ref{tab:peer-interaction-summary} summarizes how Theorems~\ref{thm:majority-complete-finite} and~\ref{thm:majority-no-peer-interaction} fit together across the four combinations of behavioral response and advocacy-camp influence. The two theorems answer different questions. Theorem~\ref{thm:majority-complete-finite} compares strict majority correctness with the correctness probability of a randomly selected post-interaction free voter, whereas Theorem~\ref{thm:majority-no-peer-interaction} compares strict majority correctness with and without peer interaction. Thus, when $\Delta>0$, peer interaction lowers strict majority correctness, because $M_n<M_n^{\mathrm{NP}}$. When $\Delta<0$, peer interaction raises strict majority correctness, because $M_n>M_n^{\mathrm{NP}}$, although $M_n$ remains below one half. When $\Delta=0$, both majority correctness probabilities equal one half.

\begin{table}[!htbp]
\centering
\footnotesize
\setlength{\tabcolsep}{5pt}
\renewcommand{\arraystretch}{1.20}
\caption{Finite-electorate majority correctness with and without peer interaction.}
\label{tab:peer-interaction-summary}
\begin{tabularx}{\textwidth}{@{}>{\raggedright\arraybackslash}p{0.14\textwidth}
                                >{\raggedright\arraybackslash}p{0.13\textwidth}
                                >{\raggedright\arraybackslash}p{0.18\textwidth}
                                >{\centering\arraybackslash}p{0.23\textwidth}
                                >{\raggedright\arraybackslash}X@{}}
\toprule
\textbf{Behavioral response} &
\textbf{Stronger camp} &
\textbf{Effective environment} &
\textbf{Correctness ordering} &
\textbf{Effect of peer interaction} \\
\midrule
Conformity dominant & Public-interest & Public-interest favored, $\Delta>0$ & $\tfrac12<p<M_n<M_n^{\mathrm{NP}}$ & Lowers majority correctness \\
\addlinespace[3pt]
Conformity dominant & Rent-seeking & Rent-generating favored, $\Delta<0$ & $M_n^{\mathrm{NP}}<M_n<p<\tfrac12$ & Raises majority correctness, but $M_n<\tfrac12$ \\
\addlinespace[3pt]
Opposition dominant & Public-interest & Rent-generating favored, $\Delta<0$ & $M_n^{\mathrm{NP}}<M_n<p<\tfrac12$ & Raises majority correctness, but $M_n<\tfrac12$ \\
\addlinespace[3pt]
Opposition dominant & Rent-seeking & Public-interest favored, $\Delta>0$ & $\tfrac12<p<M_n<M_n^{\mathrm{NP}}$ & Lowers majority correctness \\
\bottomrule
\end{tabularx}
\end{table}

The public-choice interpretation depends on the parameter regime. In a conformity-dominant capture environment with a stronger rent-seeking camp ($r>\tfrac12$, $\alpha_1<\alpha_2$, $\Delta<0$), peer interaction raises majority correctness relative to the no-peer-interaction benchmark and thus partially insulates the collective decision from the rent-seeking camp's influence advantage. In an opposition-dominant environment with a stronger public-interest camp ($r<\tfrac12$, $\alpha_1>\alpha_2$, $\Delta<0$), peer interaction likewise raises majority correctness relative to the no-peer-interaction benchmark and thus partially limits the backlash whereby greater public-interest influence can reduce, rather than increase, support for the public-interest alternative. In both adverse cases, however, this increase in majority correctness is not large enough to make a correct majority more likely than not: $M_n$ remains below one half. Conversely, whenever the combination of advocacy-camp influence and the electorate's behavioral response favors the public-interest alternative ($\Delta>0$), peer interaction lowers majority correctness relative to the no-peer-interaction benchmark and thereby dissipates part of that favorable advantage.

Theorem~\ref{thm:majority-no-peer-interaction} should not be interpreted as saying that positive pairwise correlation lowers majority correctness whereas negative pairwise correlation raises it. In the no-peer-interaction benchmark, the free voters are independent. With peer interaction, Equation~\eqref{eq:rho} shows that their pairwise correlation is positive when $r>\tfrac12$ and negative when $r<\tfrac12$. Yet within each of these behavioral regimes, peer interaction can either raise or lower majority correctness depending on the ordering of $\alpha_1$ and $\alpha_2$. When $r>\tfrac12$, peer interaction lowers majority correctness if $\alpha_1>\alpha_2$ ($\Delta>0$) but raises it if $\alpha_1<\alpha_2$ ($\Delta<0$). When $r<\tfrac12$, peer interaction raises majority correctness if $\alpha_1>\alpha_2$ ($\Delta<0$) but lowers it if $\alpha_1<\alpha_2$ ($\Delta>0$). Thus, the sign of pairwise correlation alone does not determine whether peer interaction raises or lowers majority correctness; the relevant condition is the sign of $\Delta=(2r-1)(\alpha_1-\alpha_2)$, which combines the behavioral response with the ordering of the advocacy camps' effective influence weights. In addition, when $r<1$ and $\Delta\neq0$, peer interaction changes not only dependence among voters but also the marginal correctness probability, moving $p$ toward one half relative to $p^{\mathrm{NP}}$; at $r=1$, the marginal correctness probabilities are equal. The majority comparison in Theorem~\ref{thm:majority-no-peer-interaction} therefore reflects the full change in the stationary voting distribution induced by peer interaction, rather than an effect of pairwise correlation alone.

ESM Sections~B and~C extend the numerical analysis of Theorems~\ref{thm:majority-complete-finite} and~\ref{thm:majority-no-peer-interaction} across broader ranges of behavioral response, total organized influence, camp imbalance, and sparse network structure.

\subsection{Large electorate asymptotics on fully mixed populations}
\label{sec:majority-large-n}

This section studies larger electorates on complete graphs while holding both advocacy-camp influence weights fixed. In public choice terms, we compare progressively larger legislative or regulatory committees while keeping the camps' effective political reach unchanged. Holding these weights fixed isolates the effect of electorate growth from any expansion of organized advocacy. Because every free voter can interact with every other free voter, each voter has more peers available for interaction as the electorate grows and becomes less likely to encounter an advocacy camp. ESM Section~D examines numerically whether the distinction
between full conformity and persistent departures from it, established
here for complete graphs, also appears on sparse networks as the
electorate grows. With actual influence weights held fixed, the
simulations show different behavior over the electorate sizes studied. ESM Section~E examines sparse regular networks in which
each voter's number of peer contacts remains fixed, grows logarithmically,
or grows at the square root rate as the electorate expands.
ESM Section~F uses numerical analysis on complete and sparse networks to
compare fixed influence weights with weights that grow at the square root
or proportional rate with electorate size.
ESM Section~G extends the complete graph asymptotic analysis developed here to more general sequences in which both influence weights grow with electorate size.

Sections~\ref{sec:majority-complete-finite} and \ref{sec:majority-no-peer-interaction} address the \emph{nonasymptotic} side of the CJT: for a fixed odd electorate, does majority rule improve on a single free voter, and how does it compare with the no-peer-interaction benchmark? We now turn to the asymptotic side and ask what happens to strict majority correctness as the number of free voters grows. In this section, to make the dependence on electorate size explicit, let $X_n$ denote the stationary number of free voters supporting the correct alternative~$1$ in an electorate of size $n$, and let
\[
p_n:=\frac{\E[X_n]}{n}
\]
denote the finite-$n$ individual correctness probability. For odd $n$, let
\[
M_n:=\Pp\!\left(X_n\ge \frac{n+1}{2}\right)
\]
denote the finite-$n$ strict majority correctness probability.

As shown below, the large-electorate answer depends sharply on whether the society is fully conformist ($r=1$) or contains any persistent contrarian component ($0\le r<1$). We first consider full conformity. The next asymptotic theorem shows that the stronger organized advocacy camp determines how limiting majority correctness compares with limiting individual correctness. When the public-interest camp is stronger, limiting majority correctness exceeds limiting individual correctness, a favorable effect; when the rent-seeking camp is stronger, limiting majority correctness falls below limiting individual correctness, an adverse effect.

\begin{theorem}
\label{thm:majority-large-n-r1}
Assume the binary fully mixed model with $r=1$ and $\alpha_1,\alpha_2>0$. Let
\[
\Theta\sim\mathrm{Beta}(\alpha_1,\alpha_2),
\]
and define
\[
p^{*}:=\frac{\alpha_1}{\alpha_1+\alpha_2},
\qquad
M^{*}:=\Pp\!\left(\Theta>\frac12\right).
\]
Then
\[
p_n\longrightarrow p^{*},
\]
and, along odd $n$,
\[
M_n\longrightarrow M^{*}.
\]
The limiting correctness probabilities satisfy
\[
\begin{cases}
\dfrac12<p^{*}<M^{*}, & \Delta>0\quad\text{(equivalently, }\alpha_1>\alpha_2\text{)},\\[7pt]
M^{*}=p^{*}=\dfrac12, & \Delta=0\quad\text{(equivalently, }\alpha_1=\alpha_2\text{)},\\[7pt]
M^{*}<p^{*}<\dfrac12, & \Delta<0\quad\text{(equivalently, }\alpha_1<\alpha_2\text{)}.
\end{cases}
\]
where $\Delta=(2r-1)(\alpha_1-\alpha_2)=\alpha_1-\alpha_2$ is the effective directional bias evaluated at $r=1$.
\end{theorem}

The proof is provided in ESM Section~A.5.

Theorem~\ref{thm:majority-large-n-r1} shows that, under full conformity, majority aggregation moves limiting correctness farther from one half in the direction favored by the stronger organized advocacy camp. If the public-interest camp is stronger, then $M^{*}>p^{*}>\tfrac12$, so the limiting majority is more likely to be correct than an individual free voter. If the rent-seeking camp is stronger, then $M^{*}<p^{*}<\tfrac12$, so the limiting majority is even less likely to be correct. Thus, full conformity can reinforce either a favorable or an adverse organized influence environment; it does not by itself select the welfare-aligned alternative. In neither case does the majority approach certainty as in the classical independent-signal CJT.

The contrast with full conformity, as demonstrated in Theorem~\ref{thm:majority-large-n-mixed} below, yields another central result: for every fixed $r<1$, so that some degree of contrarian behavioral response persists, the directional effect of fixed organized influence vanishes in the large-electorate limit. Thus $r=1$ is the singular asymptotic case in which a fixed advocacy-camp influence imbalance can persist in the limiting correctness probabilities.

\begin{theorem}
\label{thm:majority-large-n-mixed}
Fix $\alpha_1,\alpha_2>0$ and $r\in[0,1)$.
Then, along odd $n$,
\[
p_n\longrightarrow\frac12,
\qquad
M_n\longrightarrow\frac12.
\]
\end{theorem}

The proof is provided in ESM Section~A.6.

The two large-electorate results are summarized in Table~\ref{tab:large-electorate-summary}. For comparison, the table also recalls the finite-$n$ ordering established in Theorem~\ref{thm:majority-complete-finite}. When $\alpha_1=\alpha_2$ under full conformity, or $\Delta=0$ for any fixed $r<1$, both individual and majority correctness equal one half, so the corresponding neutral cases are omitted for compactness. Table~\ref{tab:large-electorate-summary} makes the asymptotic contrast transparent by highlighting the sharp distinction between full conformity and every fixed $r<1$.

\begin{table}[!htbp]
\centering
\footnotesize
\setlength{\tabcolsep}{5pt}
\renewcommand{\arraystretch}{1.20}
\caption{Large-electorate behavior under fixed advocacy-camp influence weights.}
\label{tab:large-electorate-summary}
\begin{tabularx}{\textwidth}{@{}>{\raggedright\arraybackslash}p{0.18\textwidth}
                                >{\centering\arraybackslash}p{0.15\textwidth}
                                >{\centering\arraybackslash}p{0.20\textwidth}
                                >{\centering\arraybackslash}p{0.20\textwidth}
                                >{\raggedright\arraybackslash}X@{}}
\toprule
\textbf{Behavioral regime} &
\textbf{Finite-$n$ ordering} &
\textbf{Individual limit} &
\textbf{Majority limit} &
\textbf{Interpretation} \\
\midrule
Full conformity, $r=1$;~public-interest camp stronger ($\alpha_1>\alpha_2$) &
$\tfrac12<p_n<M_n$ &
$p_n=p^{*}>\tfrac12$ &
$M_n\to M^{*}>p^{*}>\tfrac12$ &
Favorable organized influence advantage persists \\
\addlinespace[3pt]
Full conformity, $r=1$; rent-seeking camp stronger ($\alpha_1<\alpha_2$) &
$M_n<p_n<\tfrac12$ &
$p_n=p^{*}<\tfrac12$ &
$M_n\to M^{*}<p^{*}<\tfrac12$ &
Adverse organized influence advantage persists \\
\addlinespace[3pt]
Any fixed $r<1$; $\Delta>0$ & $\tfrac12<p_n<M_n$ & $p_n\to\tfrac12$ & $M_n\to\tfrac12$ & Favorable directional effect disappears \\
\addlinespace[3pt]
Any fixed $r<1$; $\Delta<0$ & $M_n<p_n<\tfrac12$ & $p_n\to\tfrac12$ & $M_n\to\tfrac12$ & Adverse directional effect disappears \\
\bottomrule
\end{tabularx}
\end{table}

Under full conformity, peer imitation can propagate a fixed organized influence imbalance throughout the electorate: the majority correctness probability converges to a nontrivial limit, and the resulting directional advantage persists at the level of both individual and majority correctness as the electorate grows. For every fixed $r<1$, by contrast---including the opposition-dominant regime $r<\tfrac12$---both individual and majority correctness converge to one half, regardless of whether the effective directional bias $\Delta$ favors the public-interest or the rent-generating alternative. Hence neither a favorable nor an adverse organized influence advantage survives as a nontrivial majority probability. Therefore, full conformity at $r=1$ constitutes a tipping point between the two large-electorate regimes.

Theorems~\ref{thm:majority-large-n-r1} and~\ref{thm:majority-large-n-mixed} are especially striking from a CJT perspective. In the no-peer-interaction benchmark, free voters are independent and the individual correctness probability $p^{\mathrm{NP}}$ does not depend on electorate size. Whenever $p^{\mathrm{NP}}>\tfrac12$, the classical asymptotic CJT therefore applies directly, and $M_n^{\mathrm{NP}}\to1$. Once peer interaction is introduced, however, it changes marginal correctness and induces dependence among free voters, so the large-electorate conclusion changes sharply. Under full conformity, even when $p^{*}>\tfrac12$, Theorem~\ref{thm:majority-large-n-r1} yields a nontrivial limiting majority correctness probability $M^{*}$ rather than certainty. For every fixed $r<1$, Theorem~\ref{thm:majority-large-n-mixed} gives the still stronger departure that both individual and majority correctness converge to one half. In particular, the strict finite-$n$ majority advantage $M_n>p_n>\tfrac12$ when $\Delta>0$, established in Theorem~\ref{thm:majority-complete-finite} and recorded in the finite-$n$ ordering column of Table~\ref{tab:large-electorate-summary}, disappears asymptotically for every fixed $r<1$. In this precise CJT sense, endogenous peer interaction can eliminate the asymptotic majority-correctness gain completely: instead of approaching certainty, strict majority correctness converges to the random-choice benchmark of one half.

A substantive assumption underlying Theorems~\ref{thm:majority-large-n-r1} and~\ref{thm:majority-large-n-mixed} is that the effective influence weights of the two advocacy camps remain fixed as the electorate grows. ESM Section~G shows that these conclusions need not apply when the influence weights themselves scale with electorate size. In particular, the analysis of growing influence developed there demonstrates that the limiting individual and majority correctness probabilities depend on how the advocacy camps' effective weights scale with the size of the electorate, through the resulting balance between net organized influence advantage, total organized influence, and stationary vote count fluctuations. Thus, Theorems~\ref{thm:majority-large-n-r1} and~\ref{thm:majority-large-n-mixed} provide the fixed-weight complete graph benchmark, while ESM Section~G shows how their limiting conclusions can change when the advocacy camps' effective influence weights grow with the electorate.

\section{Simulations}
\label{simulations}

As with any mean-field reduction, the ER approximation averages over degree heterogeneity and local clustering. Heterogeneous or strongly structured networks can redistribute peer influence across local neighborhoods in ways that are not captured by the mean-field approximation alone. The simulations in this section therefore examine how strict majority correctness depends on network topology beyond the complete graph and Erd\H{o}s--R\'enyi networks treated analytically in the previous sections. Our goals are threefold. First, we compare strict majority correctness across several sparse and structured topologies, namely Erd\H{o}s--R\'enyi (ER), scale-free (SF), ring, and small-world (SW) networks. Second, on these networks, we examine the robustness of the two majority correctness results established in Sections~\ref{sec:majority-complete-finite} and \ref{sec:majority-no-peer-interaction} by comparing majority correctness both with the post-interaction marginal correctness probability of an individual free voter and with the majority correctness probability in the no-peer-interaction benchmark. Third, we assess the accuracy of the ER mean-field approximation developed in Section~\ref{voter-er}, both for strict majority correctness and for pairwise voter correlation.

\begin{figure}[!htbp]
\centering
\captionsetup{width=0.97\textwidth}

\figurepanel{0.47}{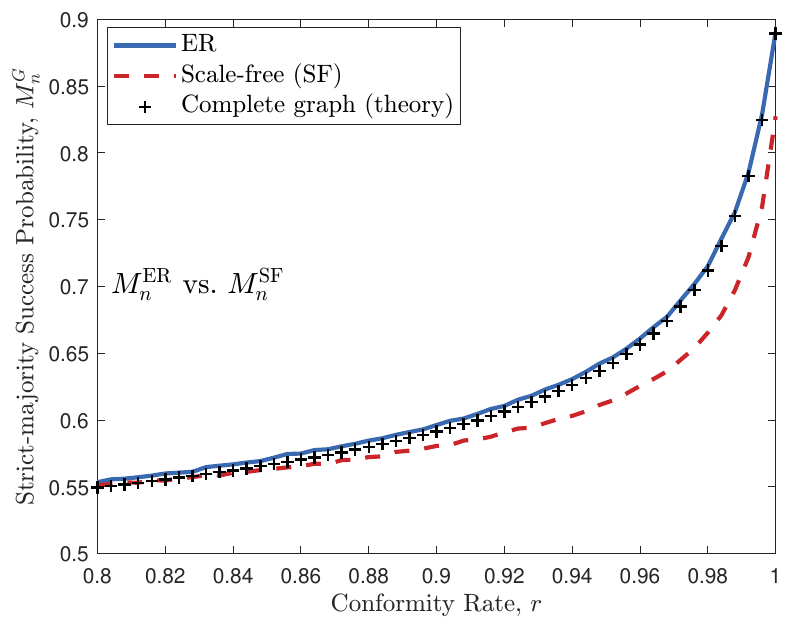}\hspace{0.02\textwidth}%
\figurepanel{0.47}{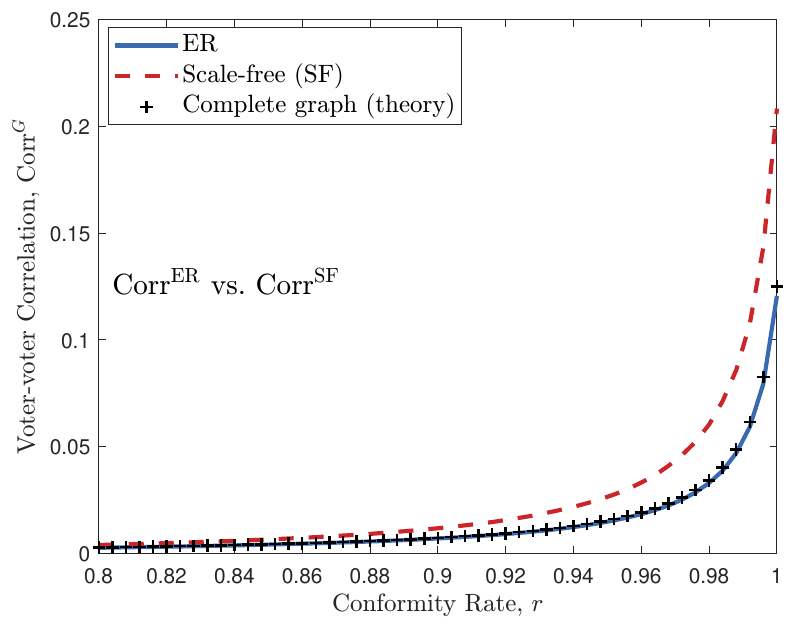}

\vspace{0.35em}

\figurepanel{0.47}{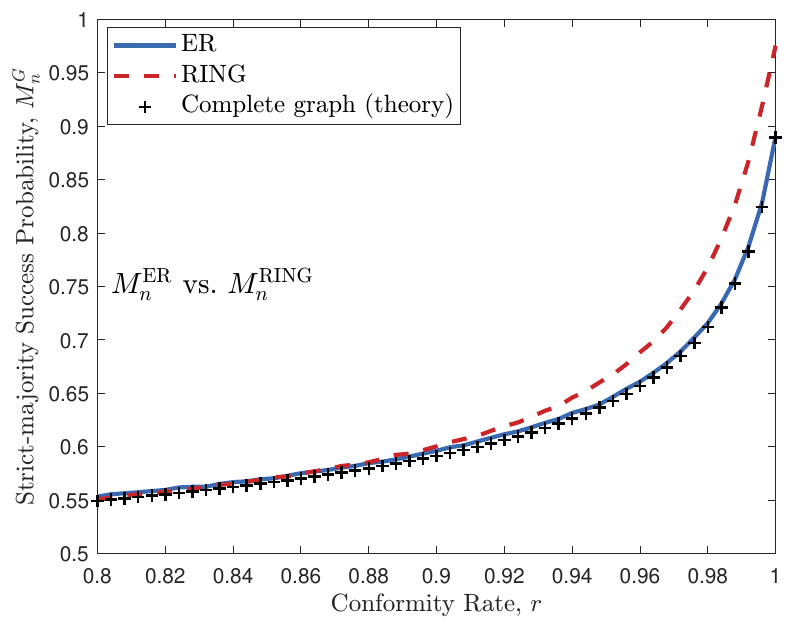}\hspace{0.02\textwidth}%
\figurepanel{0.47}{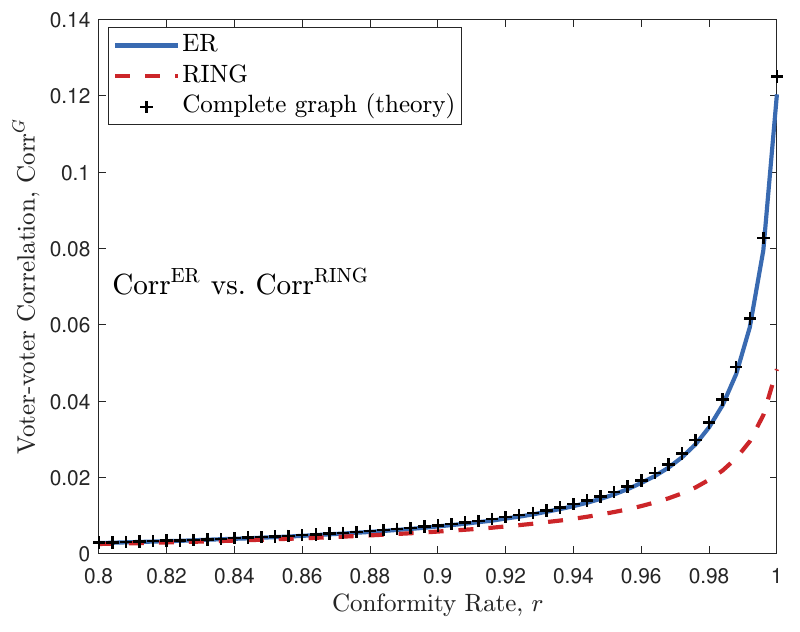}

\vspace{0.35em}

\figurepanel{0.47}{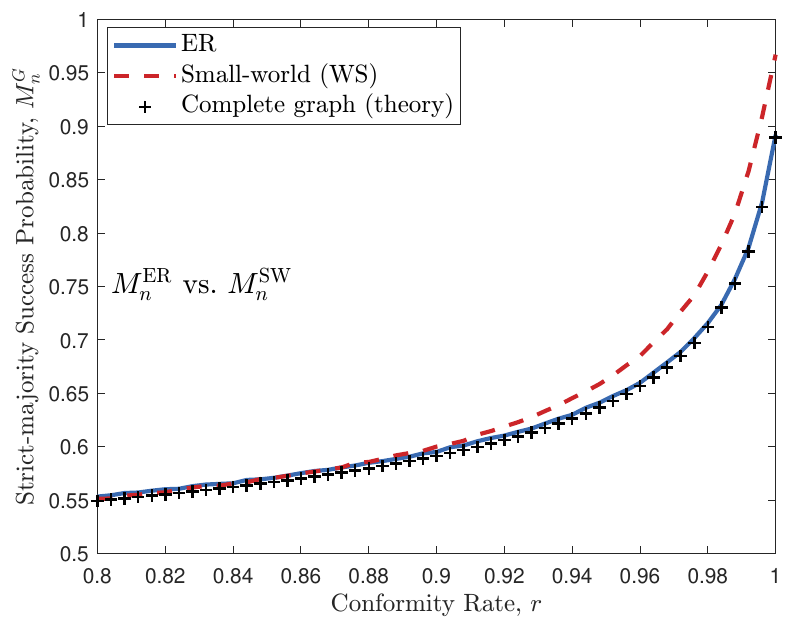}\hspace{0.02\textwidth}%
\figurepanel{0.47}{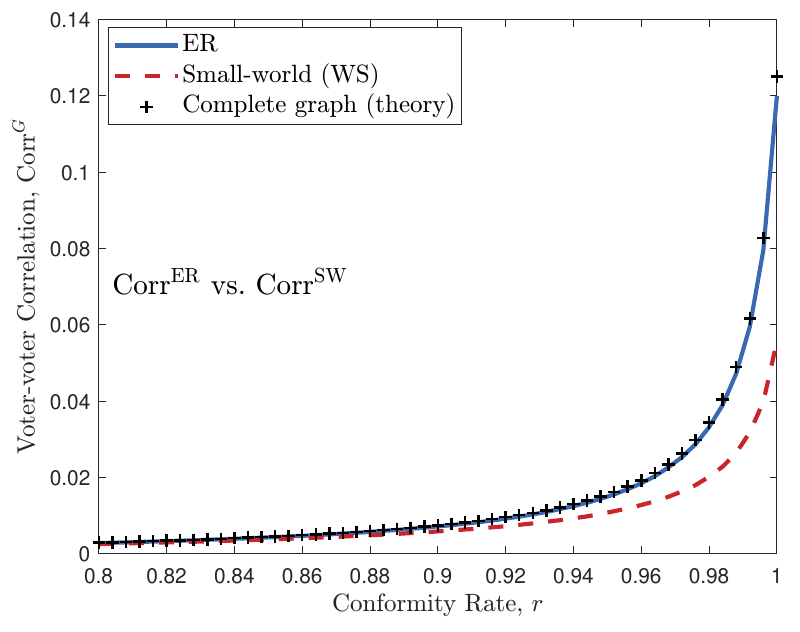}

\caption{Network comparisons for $(\alpha_1,\alpha_2)=(5,2)$, with $n=501$ free voters, mean degree $d=8$, and conformity rate $r\in[0.8,1]$. From top to bottom, the rows compare Erd\H{o}s--R\'enyi (ER) networks with scale-free (SF), ring, and small-world (SW) networks; SW rewiring is $p_{\mathrm{rewire}}=0.01$. The left column shows strict majority correctness $M_n^G$, and the right column shows pairwise voter correlation. Each panel includes the complete graph benchmark. Sparse-network influence weights are rescaled as described in Section~\ref{voter-er}. ER results closely track the benchmark; SF networks exhibit lower majority correctness and stronger positive correlation, whereas ring and SW networks exhibit higher correctness and weaker correlation. These comparisons concern $\Delta>0$. ESM Section~H (Figs.~S21--S23) gives the full comparisons for all three influence pairs.}
\label{fig:network_Mn_corr_combined}
\end{figure}

\begin{figure}[!htbp]
\centering
\captionsetup{width=0.95\textwidth}
\includegraphics[width=0.95\textwidth]{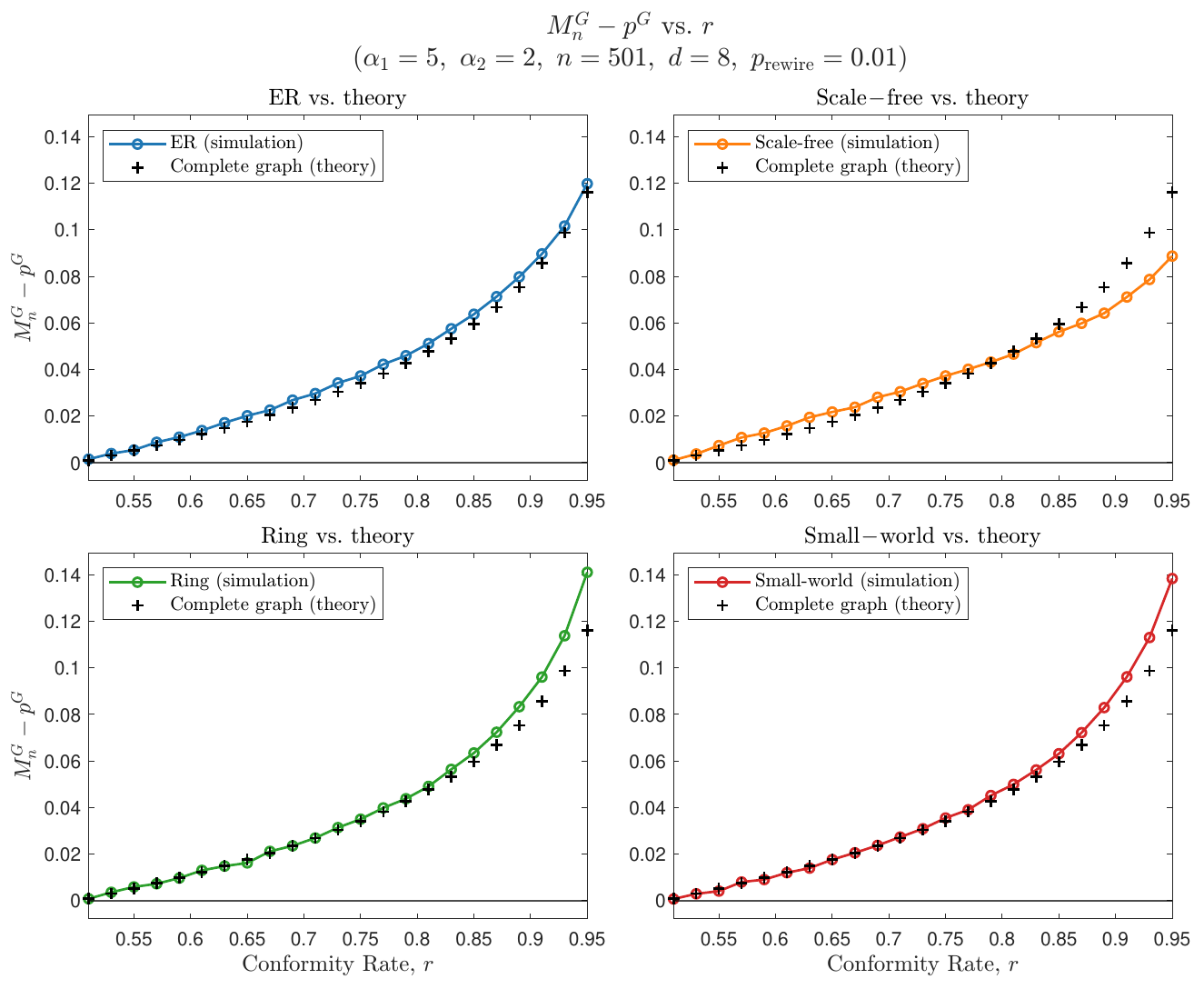}
\caption{Network analogue of the comparison in Theorem~\ref{thm:majority-complete-finite}. The four panels show $M_n^G-p^G$ as a function of the conformity rate $r$ for Erd\H{o}s--R\'enyi (ER), scale-free (SF), ring, and small-world (SW) networks, with $(\alpha_1,\alpha_2)=(5,2)$, $n=501$, $d=8$, and $p_{\mathrm{rewire}}=0.01$ for the SW networks. Here $M_n^G$ is the simulated strict majority correctness on topology $G$, and $p^G$ is the corresponding stationary marginal correctness of a single free voter after the campaign phase. In each panel, the black ``+'' markers denote the complete graph benchmark. Across all four topologies, the plotted quantity remains positive throughout the displayed range of $r$, numerically extending, for the $\Delta>0$ case considered here, the inequality from Theorem~\ref{thm:majority-complete-finite} beyond complete graphs.}
\label{fig:all_topologies_Mn_minus_p}
\end{figure}

\begin{figure}[!htbp]
\centering
\captionsetup{width=0.95\textwidth}
\includegraphics[width=0.95\textwidth]{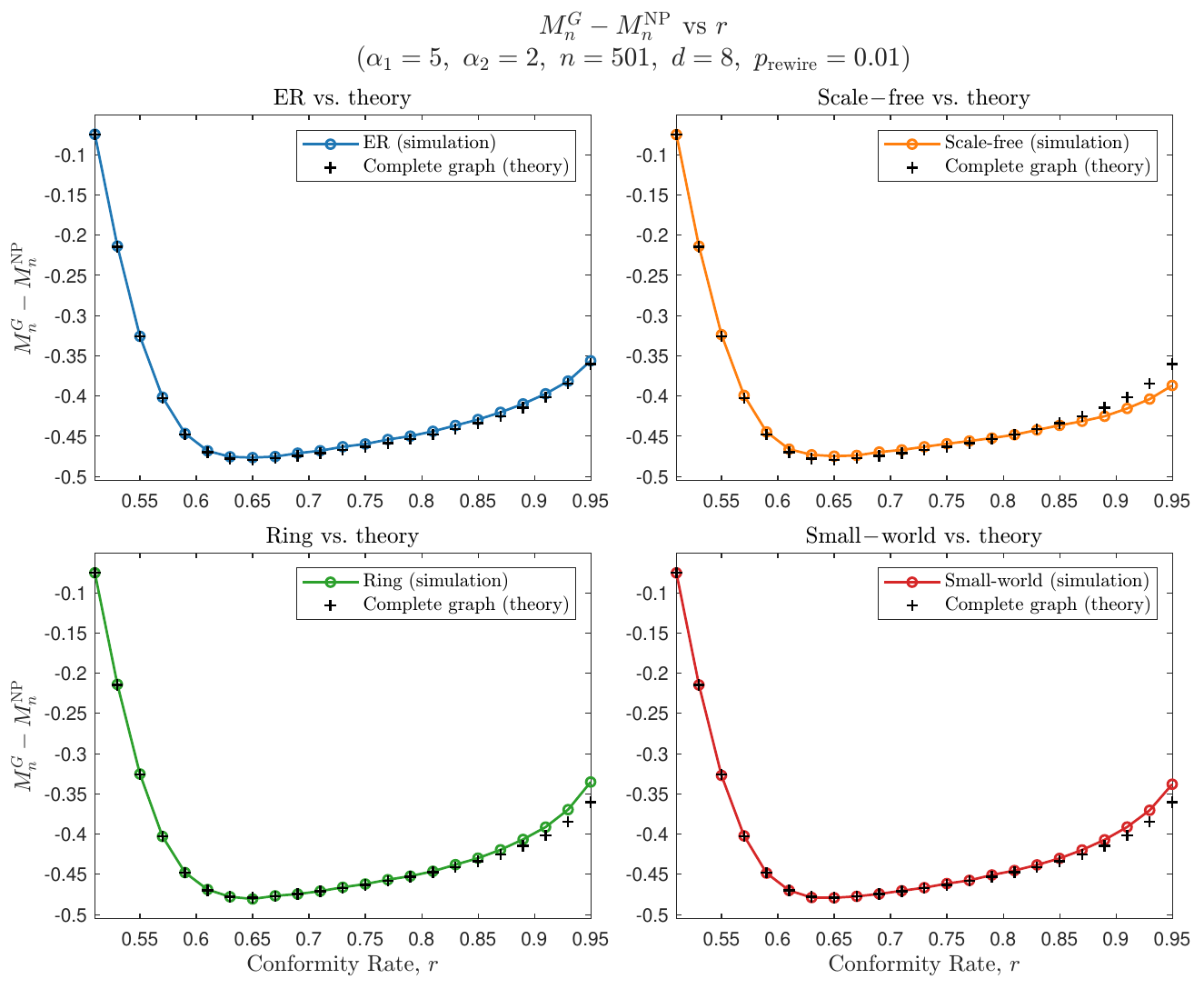}
\caption{Network analogue of the comparison in Theorem~\ref{thm:majority-no-peer-interaction}. The four panels show $M_n^G-M_n^{\mathrm{NP}}$ as a function of the conformity rate $r$ for Erd\H{o}s--R\'enyi (ER), scale-free (SF), ring, and small-world (SW) networks, with $(\alpha_1,\alpha_2)=(5,2)$, $n=501$, $d=8$, and $p_{\mathrm{rewire}}=0.01$ for the SW networks. Here $M_n^G$ is the simulated strict majority correctness on topology $G$, and $M_n^{\mathrm{NP}}$ is the strict majority correctness probability in the no-peer-interaction benchmark in which free voters do not influence one another. In each panel, the black ``+'' markers denote the complete graph benchmark. Across all four topologies, the plotted quantity remains negative throughout the displayed range of $r$, numerically extending the favorable-environment branch ($\Delta>0$) of Theorem~\ref{thm:majority-no-peer-interaction} beyond complete graphs.}
\label{fig:all_topologies_Mn_minus_MnNP}
\end{figure}

We organize the simulation results as follows. Fig.~\ref{fig:network_Mn_corr_combined} compares simulated strict majority correctness $M_n^G$ and pairwise voter correlation across the four network families for one representative influence pair, where $G$ denotes the underlying topology. Figs.~\ref{fig:all_topologies_Mn_minus_p} and~\ref{fig:all_topologies_Mn_minus_MnNP} return to the two majority correctness comparisons from Sections~\ref{sec:majority-complete-finite} and \ref{sec:majority-no-peer-interaction} and study how they behave on ER, SF, ring, and SW networks.

Here, we deliberately report a compact set of representative network
comparisons. ESM Sections~B and~C extend the finite-electorate comparisons in Theorems~\ref{thm:majority-complete-finite} and \ref{thm:majority-no-peer-interaction} across broader parameter ranges and sparse network settings. ESM Sections~D, E, and~F provide additional simulations of increasing electorate sizes, fixed and growing neighborhoods, and influence weights that scale with electorate size, respectively. ESM Section~H presents the comparisons from
Fig.~\ref{fig:network_Mn_corr_combined} for three influence pairs,
including the pair shown there. ESM Section~I examines how increasing
the SW rewiring probability changes the difference in majority
correctness between SW and ER networks.

Throughout this section, the simulations use $n=501$ free voters and retention probability $\ell=0$. For the ER networks, each pair of free voters is connected independently with probability $\frac{d}{n-1}$, where $d=8$ is the expected number of other free voters who are neighbors of a given free voter. For the SF case we use Barab\'asi--Albert networks \citep{albert2002statistical} with seed size $m_0=9$ and attachment parameter $m=4$, yielding mean degree approximately $2m=8$. For the ring case we use a deterministic ring lattice with average free voter degree $8$, in which each free voter is connected to neighbors at offsets $\pm1,\ldots,\pm4$ with periodic boundary conditions. For the SW case we construct the networks from the same ring lattice with average degree $8$ by rewiring each clockwise edge independently to a uniformly chosen non-neighbor, while keeping the graph undirected and simple \citep{watts1998collective}. Thus all four network topologies are compared at essentially the same average connectivity.

For ER, SF, and SW, we simulate $1000$ fixed graph realizations for each value of the conformity rate $r$. For the ring network, which is deterministic, we instead average over $1000$ simulation runs on the same graph. In all cases, the process is run for a burn-in period of 1000 Monte Carlo sweeps (each consisting of $n$ update attempts), followed by 1000 stationary samples separated by 10 sweeps, and the reported quantities are averaged over realizations.

To compare sparse networks with the complete graph theory, we use the rescaling described in Section~\ref{voter-er}. Specifically, if $(\alpha_1,\alpha_2)$ denotes the complete graph parameter pair, then the corresponding sparse network simulations use
\[
\alpha_i^{\mathrm{G}}=\alpha_i\,\frac{d}{n-1},
\qquad i=1,2,
\]
with $d=8$. This is equivalent to comparing the network simulations with the complete graph formulas under the rescaled complete graph parameter mapping in Equation~\eqref{eq:alpha-eff}. For the pairwise correlation plots shown in Fig.~\ref{fig:network_Mn_corr_combined}, the simulated correlation is estimated from the stationary samples of $X_t$ using the identities from Section~\ref{voter-moments}. Let
\[
\widehat p^{\,G}=\frac{\overline X}{n},
\qquad
\widehat q^{\,G}=\frac{\overline{X(X-1)}}{n(n-1)},
\]
where the bars denote averages over stationary samples and $G$ labels the underlying network topology. Then the simulated correlation for a randomly chosen pair of free voters is estimated by
\[
\widehat{\mathrm{Corr}}^{\,G}
=
\frac{\widehat q^{\,G}-\bigl(\widehat p^{\,G}\bigr)^2}{\widehat p^{\,G}\bigl(1-\widehat p^{\,G}\bigr)}.
\]
In Fig.~\ref{fig:network_Mn_corr_combined}, we compare these estimates for all four network topologies with the ER mean-field counterpart \eqref{corr_er}.

Fig.~\ref{fig:network_Mn_corr_combined} compares the four network families using $(\alpha_1,\alpha_2)=(5,2)$, the influence pair also used in Figs.~\ref{fig:all_topologies_Mn_minus_p} and~\ref{fig:all_topologies_Mn_minus_MnNP}. From top to bottom, the rows compare ER with SF, ring, and SW networks; the left column shows strict majority correctness and the right column shows pairwise voter correlation. The full comparisons for $(\alpha_1,\alpha_2)=(0.75,0.3)$, $(2.5,1)$, and $(5,2)$ are provided in ESM Section~H (Figs.~S21--S23).

The top row compares ER and SF networks. First, the ER curves closely track the complete graph benchmark, providing numerical support for the ER mean-field reduction developed in Section~\ref{voter-er}. Second, throughout the displayed range of $r$, strict majority correctness is lower on SF networks than on ER networks. Third, SF networks exhibit stronger positive correlations between voters, implying less independent variation in their final vote intentions; in these simulations, this stronger dependence is associated with lower majority correctness. These comparisons indicate that network topology affects majority correctness in part through the dependence structure among free voters. Relative to ER networks, the heterogeneous hub structure of SF networks creates a stronger common-source effect because many voters repeatedly respond to the same highly connected peers, producing greater alignment in their vote intentions. In the cases shown, the organized influence environment favors alternative~1, so the effective directional bias satisfies $\Delta>0$. The stronger positive dependence generated by the SF topology therefore reduces independent variation among voters and lowers strict majority correctness.

The middle row of Fig.~\ref{fig:network_Mn_corr_combined} compares ER and ring networks and shows the reverse ordering: the ring topology yields higher strict majority correctness than ER throughout the plotted range. At the same time, the correlation panels show that ring networks systematically generate lower pairwise voter--voter correlations than ER. The complete graph benchmark again remains closely aligned with the ER simulation curves, consistent with the ER mean-field reduction developed in Section~\ref{voter-er}. The ring topology departs from this ER-like behavior in the direction of weaker dependence and higher majority correctness. Relative to ER, the local structure of the ring network suppresses long-range coordination and weakens the common source effects induced by peer influence. In the present setting, where $\Delta>0$, this weaker dependence preserves greater independent variation among free voters and therefore raises strict majority correctness.

The bottom row of Fig.~\ref{fig:network_Mn_corr_combined} compares ER and SW networks, with SW rewiring probability $p_{\mathrm{rewire}}=0.01$. The SW topology also yields higher strict majority correctness and lower positive pairwise voter correlation than ER throughout the plotted range. The complete graph benchmark again remains closely aligned with the ER curves, consistent with the ER mean-field reduction from Section~\ref{voter-er}. Together, the three rows support the following pattern when the effective directional bias favors the correct alternative ($\Delta>0$): stronger positive dependence is associated with lower majority correctness, whereas weaker dependence is associated with higher majority correctness. ESM Section~C (Figs.~S4--S5) shows that the majority-correctness ranking can reverse when $\Delta<0$, even though the scale-free networks continue to exhibit stronger positive dependence.

Across the three influence pairs, the SW majority-correctness advantage over ER persists for $p_{\mathrm{rewire}}\in\{0.01,0.05,0.10,0.20\}$ but narrows as rewiring increases (ESM Section~I, Fig.~S24). These comparisons concern $\Delta>0$ and do not establish a general ranking of network architectures.

We now return to the two majority correctness comparisons from Sections~\ref{sec:majority-complete-finite} and \ref{sec:majority-no-peer-interaction} and examine how they behave on sparse and structured networks. Fig.~\ref{fig:all_topologies_Mn_minus_p} studies the analogue of Theorem~\ref{thm:majority-complete-finite} by plotting $M_n^G-p^G$ for ER, SF, ring, and SW networks, where $p^G$ denotes the stationary marginal correctness probability of a single free voter on topology $G$. Throughout this comparison we use $(\alpha_1,\alpha_2)=(5,2)$, $n=501$, $d=8$, and, for the SW case, $p_{\mathrm{rewire}}=0.01$. In each panel, the black ``+'' markers denote the complete graph benchmark. Fig.~\ref{fig:all_topologies_Mn_minus_p} shows that the majority correctness inequality for a finite electorate from Section~\ref{sec:majority-complete-finite} remains visible on all four network families considered here. In every panel, $M_n^G-p^G$ stays positive throughout the displayed range of $r$, so the simulated majority remains more accurate than a single post-interaction free voter, consistent with the analytical result of Theorem~\ref{thm:majority-complete-finite} for the complete graph when $\Delta>0$. The ER curve is again in excellent agreement with the complete graph theory, providing further numerical support for the mean-field approximation from Section~\ref{voter-er}. The SF, ring, and SW panels deviate somewhat from the complete graph benchmark, but the deviations are modest and do not alter the sign of the comparison. Thus, the majority advantage established in Theorem~\ref{thm:majority-complete-finite} holds in all four simulated network families for this parameter regime, despite substantial differences in degree heterogeneity and spatial structure. ESM Sections~B and~C extend this comparison of majority and individual correctness to additional parameter values and network settings, providing further numerical evidence for the robustness of this conclusion.

Fig.~\ref{fig:all_topologies_Mn_minus_MnNP} turns to the second majority correctness comparison and studies the network analogue of Theorem~\ref{thm:majority-no-peer-interaction}. It plots $M_n^G-M_n^{\mathrm{NP}}$ for the same four topologies and the same parameter values. Here $M_n^{\mathrm{NP}}$ is the strict majority correctness probability in the no-peer-interaction benchmark, where all edges among free voters are removed while each free voter remains exposed to the influence of the two advocacy camps. As in Fig.~\ref{fig:all_topologies_Mn_minus_p}, the black ``+'' markers denote the complete graph benchmark. Fig.~\ref{fig:all_topologies_Mn_minus_MnNP} shows that the no-peer-interaction comparison from Section~\ref{sec:majority-no-peer-interaction} is likewise robust on networks. For every topology shown, $M_n^G-M_n^{\mathrm{NP}}$ remains negative throughout the plotted range, so, for the $\Delta>0$ case considered here, endogenous interaction among free voters continues to reduce strict majority correctness relative to the corresponding no-peer-interaction benchmark. Once again, the ER curve lies very close to the complete graph theory, providing additional support for the mean-field reduction from Section~\ref{voter-er}. The SF, ring, and SW topologies show visible but still moderate departures from the complete graph benchmark, yet all preserve the same qualitative ordering. In this sense, the ordering predicted by the favorable-environment branch ($\Delta>0$) of Theorem~\ref{thm:majority-no-peer-interaction} holds in all four simulated network families, providing numerical evidence that it extends beyond the fully mixed setting. ESM Sections~B and~C likewise extend this comparison between peer interaction and the no-peer-interaction benchmark to additional parameter values and network settings, and provide further numerical support for the ordering determined by the sign of $\Delta$ in the cases examined.

\section{Implications and discussion}
\label{discussion}

\noindent\textbf{Influence aggregation and organized advocacy.} The model studied here describes the stage between organized advocacy and a collective vote. The free voters are the decision makers---citizens, legislators, regulators, committee members, or other actors who ultimately participate in the collective decision---while competing organized advocacy camps exert persistent influence in favor of the two alternatives. In the running example, a committee chooses between a public-interest policy and an industry-specific policy that produces concentrated rents at diffuse social cost. The model does not explain why either camp has greater resources or effective influence. It takes that political environment as given and asks how the network of decision makers transmits organized influence and converts it into a majority outcome.

Here, ``correctness'' means alignment with an external welfare or factual criterion. It does not imply that the updating process contains an intrinsic truth signal or that the camp supporting alternative~1 is necessarily more influential. The organized camps' influence imbalance is therefore a feature of the political environment rather than a consequence of the correctness criterion. When the public-interest camp has greater effective access, credibility, or organizational strength, the influence environment is favorable. When the rent-seeking camp is stronger, the same dynamics describe political capture. Majority correctness therefore measures whether the collective decision aligns with the external welfare or factual criterion conditional on the organized influence environment.

The effective influence weights also connect the reduced-form model to interest-group structure. A camp's effective influence weight can summarize the combined influence of multiple organizations aligned with that camp, including how frequently and intensively they contact free voters, how credible their messages are perceived to be by free voters, how persistently they advocate their position during the decision period, and how much access they have to free voters. Under the homogeneous-access assumption used here, the downstream voting process depends on the aggregate influence assigned to each side. The model therefore abstracts from how influence is distributed among organizations within a camp and from the advocacy expenditures or other resources used by organizations in either camp to generate that influence. Endogenizing these choices would require a prior lobbying stage, but the present results characterize the downstream collective choice process into which such lobbying efforts would feed.

\medskip
\noindent\textbf{Majority rule and individual correctness.} Theorem~\ref{thm:majority-complete-finite} characterizes majority rule as an amplification mechanism. Once the combined process of organized camp influence and peer interaction leaves a typical free voter more likely than not to support the public-interest alternative, majority rule improves on that voter. The gain comes from the shape of the stationary vote distribution, not from the aggregation of independent evidence. In the adverse case, where the effective directional bias favors the rent-generating alternative and individual correctness is below one half, the same theorem establishes the symmetric result: majority correctness is even lower. Majority rule therefore does not correct an adverse post-interaction individual tendency; it amplifies the disadvantage already produced by the preceding influence process.

Constitutional or procedural reliance on majority rule alone cannot neutralize systematic influence bias. Majority rule can strengthen a beneficial advantage supplied by expertise, oversight, or public-interest organization, but it can also consolidate an advantage created by concentrated rent-seeking. Evaluating a political institution therefore requires examining the process that forms the individual vote propensities, not only the rule that aggregates them.

\medskip
\noindent\textbf{Peer communication, attenuation, and capture.} The no-peer-interaction benchmark isolates the effect of peer communication. It preserves free voters' exposure to organized advocates while removing communication among the free voters themselves. This distinction is central: the benchmark does not remove campaigns, lobbying, or the organized advocacy camps; the same advocacy camps continue to influence the free voters.

Relative to the no-peer-interaction benchmark, Theorem~\ref{thm:majority-no-peer-interaction} shows that adding peer interaction moves majority correctness toward one half. When the effective directional bias $\Delta=(2r-1)(\alpha_1-\alpha_2)$ favors the public-interest alternative, peer interaction lowers majority correctness relative to the benchmark, although majority correctness remains above one half. When $\Delta$ favors the rent-generating alternative, peer interaction raises majority correctness relative to the benchmark, although a correct majority remains less likely than not. The theorem therefore shows that peer communication acts as an attenuation mechanism: it lowers majority correctness when the effective directional bias favors the public-interest alternative and raises majority correctness when the effective directional bias favors the rent-generating alternative.

This formulation separates two politically distinct sources of an adverse effective environment. Under conformity-dominant updating, a stronger rent-seeking camp pushes free voters toward the rent-generating alternative; peer interaction partially limits this capture by raising majority correctness relative to the no-peer-interaction benchmark, although it remains below one half. Under opposition-dominant updating, a stronger public-interest camp can generate a backlash because free voters are more likely to oppose than imitate the positions they encounter; peer interaction likewise partially limits this adverse inversion by raising majority correctness relative to the benchmark, although again it remains below one half. Conversely, when the effective directional bias favors the public-interest alternative, peer interaction attenuates that favorable advantage by lowering majority correctness relative to the no-peer-interaction benchmark, while leaving it above one half.

Peer interaction also changes the dependence among free voters. Under conformity-dominant updating, pairwise vote correlation is positive, so free voters' final votes are more likely to move together. Under opposition-dominant updating, pairwise vote correlation is negative, so their final votes are more likely to offset one another. Despite this difference in the sign of vote correlation, the same majority-level attenuation result holds in both regimes: peer interaction moves majority correctness closer to one half than in the no-peer-interaction benchmark.

The simulations in Section~\ref{simulations} and ESM Sections~B and~C reproduce these two qualitative finite-electorate
comparison patterns across the network families and parameter ranges
examined, providing numerical evidence that their analogues extend beyond the fully mixed setting.

\medskip
\noindent\textbf{Network structure and political intermediation.} The effect of peer communication depends not only on whether free voters interact, but also on the structure of those interactions. The network determines who becomes an intermediary between organized advocates and the final vote. In a centralized or hub-dominated communication structure, highly connected free voters are repeatedly encountered by many others. They can therefore function as internal political brokers, such as committee chairs, caucus leaders, senior regulators, or prominent legislators, even though they are not themselves committed, fixed-state influence sources. When many decision makers repeatedly respond to the same brokers, their votes become more synchronized and independent variation across votes falls. By contrast, ring and low-rewiring small-world networks can be interpreted as stylized forms of spatially or institutionally localized communication, in which peer influence is transmitted primarily through overlapping neighborhoods rather than concentrated in a few system-wide brokers. Such structures decentralize internal political intermediation and preserve greater independent variation across voters' final choices; low-rewiring small-world
networks add a limited number of cross-neighborhood ties while retaining a predominantly local communication structure.

Within the settings examined in the simulations in Section~\ref{simulations}, where the effective directional bias favors the correct alternative ($\Delta>0$), scale-free networks produce stronger positive vote correlations and lower majority correctness than the corresponding Erd\H{o}s--R\'enyi benchmark, while rings and small-world networks with low rewiring preserve weaker dependence and higher majority correctness. ESM Section~C shows, however, that this ranking is not universal. In the conformity-dominant comparisons with $\Delta<0$, where the effective directional bias favors the incorrect alternative, the stronger dependence on scale-free networks is associated with majority correctness closer to one half and therefore with higher correctness, whereas the weaker dependence on ring and small-world networks with low rewiring allows majority correctness to move farther below one half. Thus, the simulated network patterns should not be interpreted as universal institutional rankings. From a public choice perspective, localized and decentralized communication is not intrinsically beneficial: by dispersing internal political intermediation and preserving greater independent variation across final votes, it allows majority correctness to move farther
from one half in the direction of the effective directional bias. This improves majority correctness when $\Delta>0$ but reduces it when $\Delta<0$.

\medskip
\noindent\textbf{Large electorates and organized influence.} The preceding network results also raise the question of how these mechanisms behave as the political body grows. The large-electorate results of Theorems~\ref{thm:majority-large-n-r1} and~\ref{thm:majority-large-n-mixed} do not say that larger electorates, legislatures, or committees are generally incapable of accurate choice. They study a particular sequence of networks in which the effective influence weights of both organized advocacy camps remain fixed while every free voter acquires an expanding set of interaction partners who are also free voters. Under full conformity, the stronger camp's directional advantage remains visible in the limiting majority, whether that advantage favors the public-interest or rent-generating alternative. At every fixed $r<1$, by contrast, both favorable and adverse directional effects are diluted until individual and majority correctness approach one half, the benchmark corresponding to random choice.

ESM Sections~D and~E show that sparse-network behavior depends on how organized influence is treated as the electorate grows. Matching advocacy exposure to the complete graph at each electorate size gives patterns consistent with the distinction between full conformity and persistent contrarian updating in the cases examined. With fixed actual weights on sparse ER and ring networks, however, majority correctness can increase even for $r<1$, and the full-conformity majority estimates can exceed the complete graph limits at the same weights. These simulations therefore do not support applying Theorems~\ref{thm:majority-large-n-r1} and~\ref{thm:majority-large-n-mixed} directly to sparse networks with fixed actual weights.

An important extension is to relax the assumption that the advocacy camps' effective influence weights remain fixed as the electorate grows. Organized interests may respond to a larger electorate or legislature by increasing expenditures, expanding contacts, hiring additional lobbyists, or targeting pivotal members. ESM Sections~F and~G examine this possibility numerically and analytically, respectively, within the conformity-dominant and full-conformity regimes, by allowing both organized camp weights to grow with electorate size. They show that the large-electorate conclusions obtained under the fixed-weight assumption can change when organized influence grows: the outcome depends on how total influence and the net camp advantage grow relative to electorate size and to stationary vote-count fluctuations.

\medskip
\noindent\textbf{A principal--agent extension.} The present model does not assign the advocacy camps and free voters formal strategic roles as principals and agents. A principal--agent extension could do so while endogenizing the effective influence weights, treating the advocacy camps as competing principals and the free voters as agents. Because both camps would seek to influence the same set of decision makers, this structure would be closely related to common agency models of lobbying, but with a network of multiple agents whose individual decisions are ultimately aggregated by majority rule. The present model would then serve as the downstream interaction and collective choice stage of a broader principal--agent game.

To make this a genuine principal--agent extension rather than a relabeling of the present reduced-form model, the advocacy camps would need explicit objectives and strategic influence choices. They might choose costly lobbying effort, access, information provision, campaign intensity, or other instruments that determine their realized effective influence. The effective influence weights that are taken as given in the present paper would thereby become endogenous outcomes of strategic choices made by the competing organized actors. The free voters, as agents, could also be given strategic choices rather than following an entirely exogenous behavioral response rule and communication network. For example, they could choose how to respond to advocacy and peer positions, including whether or how strongly to imitate or oppose them, how much communication effort to exert, or which communication ties to form or maintain. Such choices could endogenize the conformity--opposition response and, in an extension with endogenous network formation, aspects of the peer communication network.

In such a model, the competing principals would have to anticipate the downstream social interaction process when choosing their influence efforts. The return to additional advocacy would depend not only on direct access to decision makers but also on the anticipated conformity--opposition responses of the free voters and, if network formation were endogenized, on the communication ties that free voters choose to form. In an opposition-dominant environment, greater exposure to a camp can reduce support for the alternative it advocates, so stronger lobbying can generate backlash rather than a larger political advantage. Optimal influence effort could therefore be nonmonotonic, and sufficiently aggressive advocacy could become self-defeating. The present results therefore provide the downstream collective choice mechanism needed to study such strategic feedback.

\medskip
\noindent\textbf{Scope and limitations.} Several limitations define the scope of the present analysis. First, the effective influence weights are exogenous and do not arise from modeled choices over lobbying effort, resource mobilization, access to free voters, or information provision. Second, all free voters have homogeneous access to the organized advocacy camps; targeted lobbying and differences across free voters in the perceived credibility of a camp's messages could make organized influence heterogeneous across decision makers. Third, the common response parameter excludes systematic differences between reactions to peers and to advocacy camps, such as a tendency to follow colleagues while resisting organized advocates, or vice versa. Using the same response parameter ties voters' reactions to organized influence to the peer responses that generate dependence among their votes. Our results on peer communication and majority correctness are established under this restriction. Fourth, the free voters possess no independent private signals, so the model cannot study whether communication among them helps combine independently held information and thereby improves collective accuracy. Fifth, the communication network is fixed during the modeled period, whereas political relationships and vote intentions may coevolve. Sixth, although ESM Sections~B and~C provide substantially broader robustness checks across parameters and network settings, exact network rankings outside the complete and mean-field Erd\H{o}s--R\'enyi cases remain simulation findings and should be interpreted as numerical evidence rather than universal topology rankings. In particular, the sequences of regular networks with growing neighborhoods in ESM Section~E provide numerical finite-electorate evidence, not asymptotic network theorems. The simulations also suggest that differences in voter dependence help explain the observed network rankings. Within the settings examined, stronger positive vote correlations are associated with majority correctness closer to one half, whereas weaker dependence is associated with majority correctness farther from one half in the direction of the effective directional bias. This relationship is a numerical finding rather than a general theorem; pairwise correlation alone does not determine majority correctness.

These limitations suggest extensions involving targeted influence, private information, and endogenous networks. The principal--agent extension described above could be developed further by combining strategic lobbying with targeted influence, allowing each advocacy camp to direct different levels or forms of influence effort toward different free voters, and allowing the same camp's messages to have different perceived credibility across voters. Private information could be added to distinguish the transmission of independently held evidence from social influence generated by the advocacy positions and peer vote intentions encountered during interaction, and evolving networks could permit decision makers to change communication partners over time. These extensions could build on the model's mapping from organized influence to correlated votes and majority outcomes.

Majority rule is the endpoint of a political process. Organized interests shape the external influence environment, free voters respond to and transmit those pressures through their communication network, and majority rule converts the resulting vote propensities into a collective outcome. Public choice analysis must therefore ask not only how votes are counted, but also how organized pressure and institutional intermediation produce the votes that are counted.

\vspace{1em}
\noindent\textbf{Funding} The authors received no financial support for the research, authorship, or publication of this article.

\begingroup
\bibliographystyle{publicchoice}
\bibliography{discussion_public_choice}
\endgroup

\end{document}